\pdfoutput=1  
\documentclass[10pt,a4paper,twocolumn]{article}

\usepackage[a4paper,top=20mm,bottom=22mm,left=17mm,right=17mm,columnsep=6mm]{geometry}
\usepackage[T1]{fontenc}
\usepackage{newtxtext,newtxmath}   
\usepackage{authblk}               

\usepackage{lineno}
\usepackage{anyfontsize} 

\usepackage{amsmath}
\usepackage{subfig}
\usepackage{multirow}
\usepackage{array}
\usepackage{pdflscape}
\usepackage{xcolor}
\usepackage[flushleft]{threeparttable}
\usepackage{booktabs}
\usepackage{xfrac}
\usepackage{graphicx}
\graphicspath{{figs/}}
\usepackage{float}
\usepackage{makecell}
\usepackage{soul}
\usepackage{siunitx}
\usepackage{placeins}
\usepackage{afterpage}

\usepackage{acro}
\DeclareAcronym{AFM}{
  short = AFM,
  long = atomic force microscopy
}

\DeclareAcronym{APB}{
  short = APB,
  long = antiphase boundary,
  long-plural-form = {antiphase boundaries}
}

\DeclareAcronym{BCC}{
  short = bcc,
  long = body-centred cubic
}

\DeclareAcronym{CALPHAD}{
  short = CALPHAD,
  long = calculation of phase diagrams
}

\DeclareAcronym{CESF}{
  short = CESF,
  long = complex extrinsic stacking fault
}

\DeclareAcronym{CESF-2}{
  short = CESF-2,
  long = two-layer complex extrinsic stacking fault
}

\DeclareAcronym{CISF}{
  short = CISF,
  long = complex intrinsic stacking fault
}

\DeclareAcronym{CJ}{
  short = CJ,
  long = closing jog
}

\DeclareAcronym{CRSS}{
  short = CRSS,
  long = critical resolved shear stress,
  long-plural-form = {critical resolved shear stresses},
  short-plural-form = {CRSS values}
}

\DeclareAcronym{DDD}{
  short = DDD,
  long = discrete dislocation dynamics
}

\DeclareAcronym{DFT}{
  short = DFT,
  long = density functional theory
}

\DeclareAcronym{DIC}{
  short = DIC,
  long = digital image correlation
}

\DeclareAcronym{EAM}{
  short = EAM,
  long = embedded-atom method
}

\DeclareAcronym{EDX}{
  short = EDX,
  long = energy-dispersive X-ray spectroscopy
}

\DeclareAcronym{EMTO-CPA}{
  short = EMTO--CPA,
  long = exact muffin-tin orbitals with the coherent potential approximation
}

\DeclareAcronym{FCC}{
  short = fcc,
  long = face-centred cubic
}

\DeclareAcronym{FEM}{
  short = FEM,
  long = finite element method
}

\DeclareAcronym{FS}{
  short = FS,
  long = Finnis--Sinclair
}

\DeclareAcronym{HREM}{
  short = HREM,
  long = high-resolution electron microscopy
}

\DeclareAcronym{KWL}{
  short = KWL,
  long = Kear--Wilsdorf lock
}

\DeclareAcronym{MK}{
  short = MK,
  long = macrokink
}

\DeclareAcronym{PBE}{
  short = PBE,
  long = Perdew--Burke--Ernzerhof
}

\DeclareAcronym{PN}{
  short = PN,
  long = Peierls--Nabarro
}

\DeclareAcronym{PPV}{
  short = PPV,
  long = Paidar--Pope--Vitek
}

\DeclareAcronym{SESF}{
  short = SESF,
  long = superlattice extrinsic stacking fault
}

\DeclareAcronym{SISF}{
  short = SISF,
  long = superlattice intrinsic stacking fault
}

\DeclareAcronym{SK}{
  short = SK,
  long = superkink
}

\DeclareAcronym{STEM}{
  short = STEM,
  long = scanning transmission electron microscopy
}

\DeclareAcronym{STM}{
  short = STM,
  long = scanning tunnelling microscopy
}

\DeclareAcronym{SVPN}{
  short = SVPN,
  long = semidiscrete variational Peierls--Nabarro
}

\DeclareAcronym{TC}{
  short = T/C,
  long = tension/compression
}

\DeclareAcronym{$T_\text{p}$}{
  short = $T_\text{p}$,
  long = breakdown temperature,
}

\DeclareAcronym{TEM}{
  short = TEM,
  long = transmission electron microscopy
}

\DeclareAcronym{TK}{
  short = TK,
  long = Takeuchi--Kuramoto
}

\DeclareAcronym{VC}{
  short = VC,
  long = Voter--Chen
}

\DeclareAcronym{WHR}{
  short = WHR,
  long = work-hardening rate
}

\DeclareAcronym{YSA}{
  short = YSA,
  long = yield strength anomaly,
  long-plural-form = {yield strength anomalies}
}

\usepackage[colorlinks=true,urlcolor=blue,citecolor=blue,linkcolor=blue]{hyperref} 
\usepackage{doi}
\usepackage{cleveref} 

\title{\bfseries Strength at high temperatures: what we still don't know about anomalous yielding in L1$\mathbf{_2}$ intermetallics and Ni-based superalloys}

\author[1]{Benjamin Zelin}
\author[1,2]{Yilun Gong}
\author[1]{Roger C. Reed}
\affil[1]{Department of Materials, University of Oxford, Parks Road, Oxford OX1~3PH, United Kingdom}
\affil[2]{Inorganic Chemistry Laboratory, Department of Chemistry, University of Oxford, South Parks Road, Oxford OX1~3QZ, United Kingdom}
\affil[3]{Department of Materials Science and Metallurgy, University of Cambridge, 27 Charles Babbage Road, Cambridge CB3~0FS, United Kingdom} 
\affil[ ]{Corresponding author: \href{mailto:benjamin.zelin@materials.ox.ac.uk}{benjamin.zelin@materials.ox.ac.uk}}
\date{}

\begin{document}

\twocolumn[
  \begin{@twocolumnfalse}
    \maketitle
    \begin{abstract}
Ni-based superalloys derive their exceptional high-temperature strengths largely from ordered Ni$_3$Al ($\gamma'$) precipitates, which impede the motion of dislocations within the Ni-rich ($\gamma$) matrix. Remarkably, Ni$_3$Al exhibits an anomalous increase in yield strength with temperature, thought to arise from the thermally activated cross-slip locking of screw dislocations from $\{111\}$ to $\{001\}$ planes --- forming sessile configurations known as Kear--Wilsdorf locks. Classically, this mechanism has been invoked to account for the high-temperature strengths of the two phase $\gamma$/$\gamma'$ superalloys, however, such locked configurations typically extend over length scales greater than the precipitates themselves. Whether such a mechanism transfers to the precipitate phase has rarely been examined critically. In this review we evaluate the characteristic features and proposed mechanisms of anomalous yielding in single-phase L1$_2$ intermetallics, before assessing their applicability to the two-phase superalloys. We identify several conflicting assumptions underlying existing explanations, many supported primarily by indirect interpretation of post-mortem observations. Consequently, whilst Kear--Wilsdorf locks have been observed post-mortem in $\gamma'$, it remains uncertain whether they actively contribute to yielding. Resolving this question requires a more direct understanding of dislocation behaviour in-situ, which is now increasingly feasible through advances in high-temperature mechanical testing, high-resolution microscopy and dislocation modelling. Together, these developments motivate a timely reassessment of this longstanding problem.
    \end{abstract}
    \vspace{1.5em}
  \end{@twocolumnfalse}
]

\tableofcontents


\section{Introduction}
\label{section1}
\begin{figure*}[ht]
  \centering
  \includegraphics[width=0.75\textwidth]{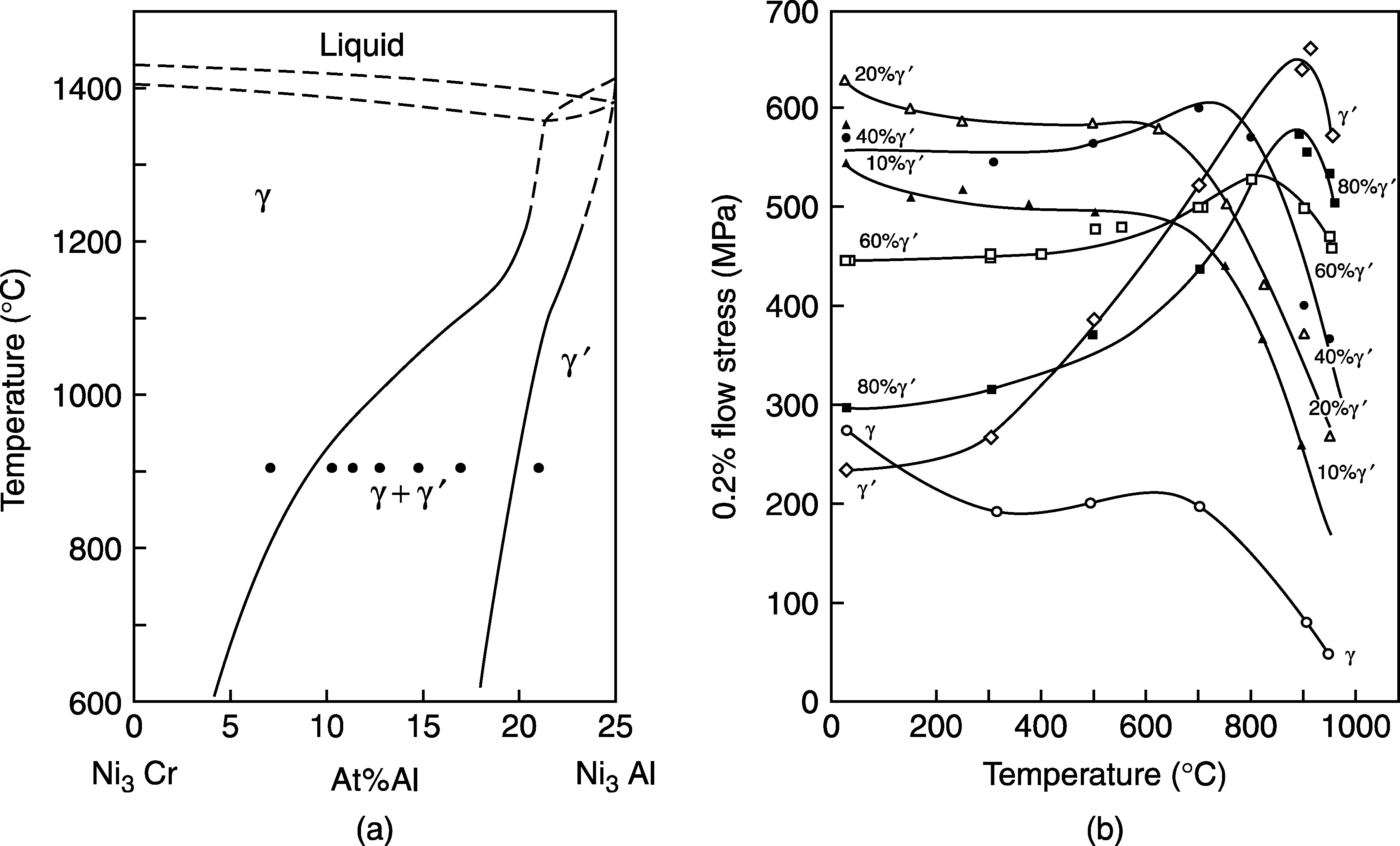}
  \caption{Influence of $\gamma'$ volume fraction on the the yield strength anomaly of a $\gamma/\gamma'$ alloy. \cite{Beardmore1969} (a) Compositions of Ni-Al-Cr alloys prepared along the $\gamma$-$\gamma'$ tie line. (b) Corresponding temperature dependent 0.2\% flow strength measurements with $\gamma'$ volume fractions indicated. Reproduced with permission from \cite{Reed2006}.}
  \label{fig:Fig1_Beardmore}
\end{figure*}

Due to their ideal combinations of strength, toughness and processability, metallic materials have become the backbone of structural engineering \cite{Ashby2019}. In high-temperature environments, however, their mechanical performance is undermined by thermally activated processes such as thermal softening, oxidation, corrosion and microstructural evolution. Moreover, as operating conditions become more demanding time-dependent phenomena such
as creep and thermo-mechanical fatigue become increasingly critical \cite{Reed2006, Pollock2006}. Nowhere are these challenges more severe than in the engines, rockets and thrusters for aerospace, space and defence applications, where structural components must retain their mechanical performance over extended periods under coupled thermal and mechanical loading.

Because of their excellent high-temperature properties, the nickel-based superalloys have become the archetypal material for such applications \cite{Guedou2022}. These materials are defined by a two-phase microstructure consisting of L1$_2$-Ni$_3$Al ($\gamma'$) precipitates dispersed within a face-centred cubic (fcc) Ni ($\gamma$) matrix. As well as exhibiting exceptional resistance to environmental degradation, their usage is justified by their unique ability to retain high yield strengths up to elevated temperatures ($\sim$\qty{800}{\celsius}),  where most metals soften \cite{Reed2014}. An important question then arises: What are the underlying mechanisms governing this remarkable behaviour?

Figure~\ref{fig:Fig1_Beardmore} summarises the seminal work of Beardmore, Davies, and Johnston \cite{Beardmore1969}, who measured the high-temperature flow strengths of a series of Ni–Cr–Al alloys along the tie-line connecting the face-centred cubic (fcc) Ni ($\gamma$) matrix and the L1$_2$-Ni$_3$Al ($\gamma'$) precipitate phase. By preparing alloys in this manner, the $\gamma'$ volume fraction can be varied whilst maintaining a constant composition. Whereas the strength of the single-phase $\gamma$ alloy decreases more or less monotonically with temperature, that of the single-phase $\gamma'$ alloy \textit{increases}, a behaviour known as anomalous yielding. In the two phase alloys an athermal regime is followed by a similar anomalous response at elevated temperatures. These results demonstrate that the $\gamma'$ phase is responsible for the exceptional retention of high-temperature strength in the superalloys. 

The above findings have motivated extensive research into the deformation behaviour of the single-phase Ni$_3$Al compound and, in particular, its anomalous yielding. This effect is generally attributed to thermally activated cross-slip locking of screw dislocations through the Kear–-Wilsdorf mechanism, leading to an increasing exhaustion of mobile dislocations \cite{Viguier2002}. However, the $\gamma'$ precipitates ($\sim$\qtyrange[range-phrase = {--}, range-units = single]{100}{500}{\nano\metre}) are typically smaller than the average Kear--Wilsdorf lock ($\sim$\qty{1}{\micro\meter}), so whether such locks can form within them remains unclear. 

The problem is of considerable technological importance: rising demand in aviation for improved fuel efficiency and reduced CO$_2$ emissions is driving the development of turbine engines capable of operating at higher temperatures and stresses \cite{Flightpath2050}. Among the factors that determine the upper service limits of these alloys, the eventual breakdown of anomalous strengthening in the $\gamma'$ phase under extreme temperatures and stresses is particularly important. Understanding both the microscopic origin of anomalous yielding and its eventual breakdown is therefore of major practical as well as scientific interest.

Motivated by this, we re-examine anomalous yielding in single-phase Ni$_3$Al and the two-phase $\gamma/\gamma'$ Ni-based superalloys, building on several historical reviews of this extensive body of work \cite{Pope1984, Veyssiere1996, Vitek1996, Pollock2002}. We reveal the formation of Kear--Wilsdorf locks on an active dislocation line are yet to be unambiguously imaged in $\gamma'$; instead inferred indirectly. A persistent limitation remains the inability to resolve the active dislocation structures in-situ during yielding. In addition, the length scale of the problem poses a substantial challenge for classical theory. Combined, these factors mean the conditions under which such locks form in both Ni$_3$Al and Ni-based superalloys remains unresolved. Nevertheless, recent advancements in high-resolution microscopy and dislocation modelling is making it possible to understand these processes with increasing fidelity. Taken together, these developments justify a critical reassessment of the problem. 


\begin{figure*}[ht]
  \centering \includegraphics[width=1.0\textwidth]{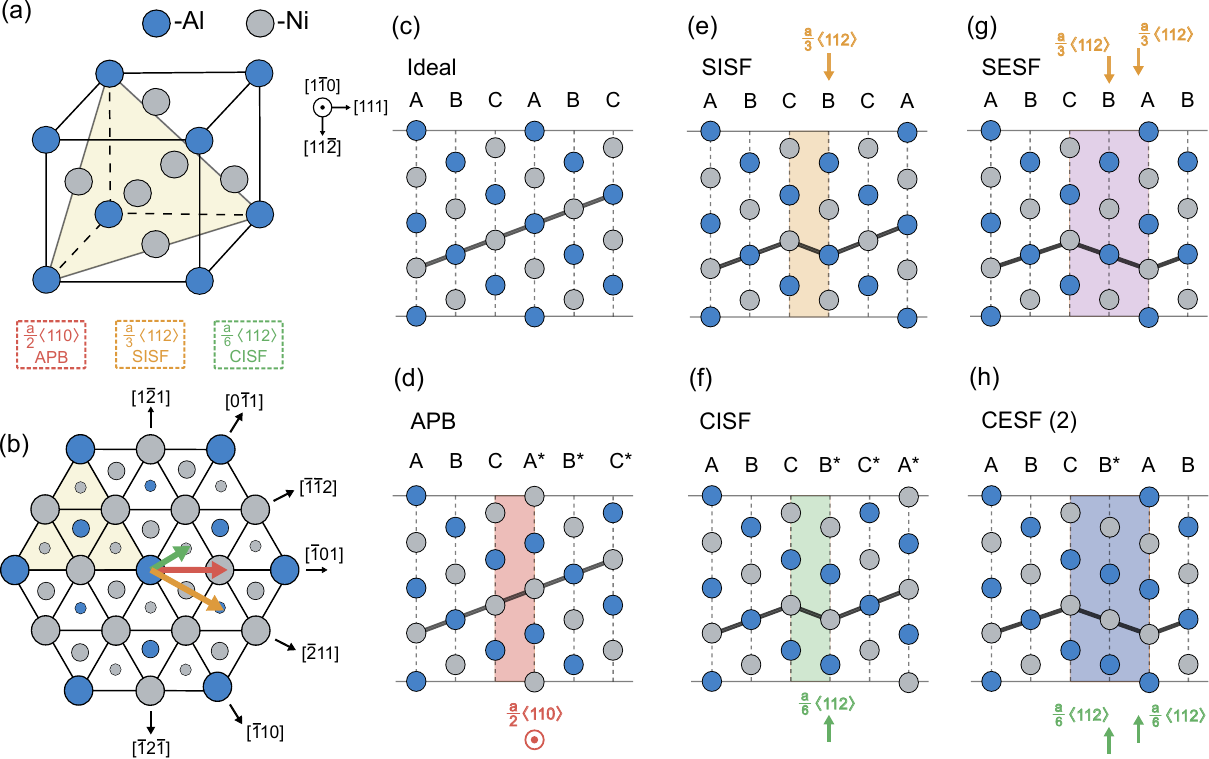}
  \caption{Ni$_3$Al (L1$_2$) crystal structure and possible planar fault configurations on the $(111)$ plane. (a) Unit cell; (b) projection of the ABC stacking sequence, with small, medium, and large spheres corresponding to atoms in the A, B, and C (111) layers respectively. The three possible single fault vectors are also displayed. (c--h) edge on view of the possible planar faults on the $(111)$ planes in the L1$_2$: (c) Ideal structure, (d) APB, (e) SISF, (f) CISF, (g) SESF, and (h) CESF-2. Adapted with permission from \cite{Eggeler2021}.}
  \label{fig:Fig2_L12_Faults}
\end{figure*}
\section{Dislocations and planar faults in
\texorpdfstring{L1$_\textbf{2}$}{L12}
intermetallics}
\label{section2}

L1$_2$ intermetallics are ordered compounds, typically based on an A$_3$B stoichiometry. Their structure may be regarded as an ordered derivative of the fcc lattice, with A atoms occupying the face-centred sites and B atoms positioned at the cube corners of the conventional unit cell. Despite this chemical ordering, the close-packed $\{111\}$ planes retain the familiar ABCABC\ldots stacking sequence.

In the anomalous yielding regime, slip in L1$_2$ compounds is dominated by $a\langle110\rangle$ superdislocations gliding on the $\{111\}$ planes. However, according to Frank’s rule, the relatively large self-energy of these superdislocations, proportional to $Gb^2$, favours dissociation into constituent partials separated by planar faults on $\{111\}$. The possible faults in the L1$_2$ structure are indicated in Figure~\ref{fig:Fig2_L12_Faults}. 

Three of these faults have been identified in the bulk L1$_2$ compounds. The first is the superlattice intrinsic stacking fault (SISF), formed by a $a/3\langle112\rangle$ displacement and accompanied by a change in stacking sequence from ABCABC to ABC$|$BC. The second is the complex intrinsic stacking fault (CISF), formed by a $a/6\langle112\rangle$ displacement, producing ABC$|$B$^\ast$C$^\ast$, where $^\ast$ denotes reversal of chemical ordering on the A and B sublattices. The third is the antiphase boundary (APB), produced by an $a/2\langle110\rangle$ displacement. Unlike the stacking faults, the APB preserves the ABCABC stacking sequence but reverses the chemical ordering, giving ABC$|$A$^\ast$B$^\ast$C$^\ast$.

As a result of these planar fault configurations, three principal dissociation modes are possible. In the APB mode, the screw superdislocation splits into two $a/2\langle10\bar{1}\rangle$ superpartials separated by an APB:

\begin{equation} \label{eq:ModeI} a\langle 10\bar{1} \rangle \;\longrightarrow\; \frac{a}{2}\langle 10\bar{1} \rangle + \text{APB} + \frac{a}{2}\langle 10\bar{1} \rangle . \end{equation}

Each superpartial may then dissociate further into two $a/6\langle112\rangle$ Shockley partials bounding a CISF:

\begin{equation} \label{eq:ModeII} \begin{aligned} a\langle 10\bar{1} \rangle \;\longrightarrow\;& \frac{a}{6}\langle 11\overline{2} \rangle + \text{CISF} + \frac{a}{6}\langle 2\overline{1}\overline{1} \rangle \\ &+ \text{APB} + \frac{a}{6}\langle 11\overline{2} \rangle + \text{CISF} + \frac{a}{6}\langle 2\overline{1}\overline{1} \rangle . \end{aligned} \end{equation}

Alternatively, dissociation may produce two $a/3\langle112\rangle$ super-Shockley partials separated by a SISF:

\begin{equation} \label{eq:ModeIII} a\langle 10\bar{1} \rangle \;\longrightarrow\; \frac{a}{3}\langle 11\overline{2} \rangle + \text{SISF} + \frac{a}{3}\langle 2\overline{1}\overline{1} \rangle . \end{equation}

The operative dissociation mode depends primarily on the relative energies and stabilities of the relevant planar faults. Using a hard-sphere model, Yamaguchi \textit{et al}. \cite{Yamaguchi1981} argued that the SISF is always stable in L1$_2$ compounds, whereas the stability of the CISF and APB depends on the nature of the chemical bonding between the A and B species.

As noted by Kear \cite{Kear1970}, two-layer extrinsic analogues of the SISF and CISF (SESF \& CESF respectively) may also occur, as shown in Figure~\ref{fig:Fig2_L12_Faults}. These configurations have not yet been confirmed in bulk L1$_2$ compounds, but they are an important dissociation mode in the $\gamma'$ phase of the two phase superalloys \cite{Kovarik2009} and are thought to arise from dislocation reactions at the $\gamma/\gamma'$ interface \cite{Rae2007}.


\begin{figure*}[ht]
  \centering \includegraphics[width=0.85\textwidth]{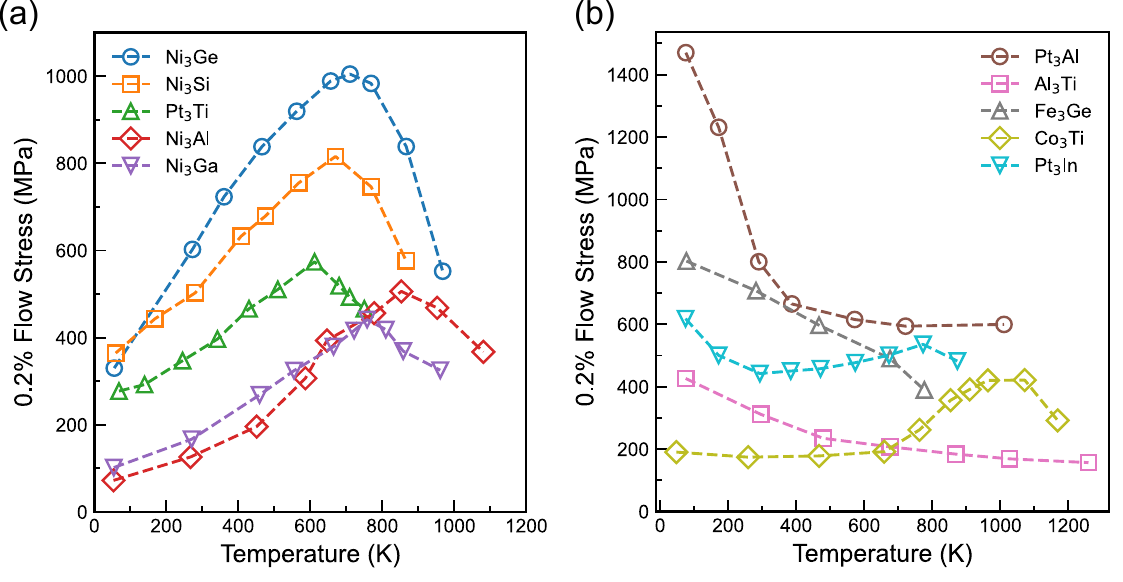}
  \caption{Experimental measurements of the temperature-dependent yield strengths of  ten L1$_2$ alloys grouped by: (a) compounds exhibiting yield anomalies, (b) compounds exhibiting normal temperature dependence over the measured low-temperature interval. Data is taken from Wee \textit{et al}. \cite{Wee1980} for polycrystals which have undergone similar heat treatments, except for Al$_3$Ti (single-crystal $[\overline{1}11]$ orientation, from \cite{Wu1994a}) and Fe$_3$Ge (polycrystal, from \cite{Suzuki1980}). Reproduced with permission from \cite{Zelin2026}.}
 \label{fig:Fig3_Yield_Anomalies}
\end{figure*}

\section{Yield anomalies in \texorpdfstring{L1$_2$}{L12} intermetallics}
\label{section3}

Figure~\ref{fig:Fig3_Yield_Anomalies} illustrates the characteristic temperature dependence of the 0.2\% flow stress for several L$1_2$ intermetallic compounds. The yield strength anomaly (YSA) denotes the increase in 0.2\% flow stress with temperature over an intermediate temperature range, up to a peak at $T_\mathrm{p}$, beyond which the flow stress decreases rapidly.

It has been confirmed by slip-trace analysis that, within the anomalous yielding regime, deformation occurs by $\langle110\rangle\{111\}$ type slip \cite{Thornton1970, StatonBevan1975a}, whereas above $T_\mathrm{p}$ it is dominated by $\langle110\rangle\{001\}$ slip on the primary $\{001\}$ cube planes. TEM studies further show that the resulting post-yield microstructures are dominated by long lengths of $a\langle110\rangle$ screw dislocations, dissociated in the APB mode \cite{Baker1985, Korner1991, Karnthaler1996, Kruml1997, Rentenberger2008}. Kear and Wilsdorf were the first to show that these dislocations lie off the primary $\{111\}$ glide planes on the intersecting $\{010\}$ cross-slip planes \cite{Kear1962, Copley1967}. The lack of edge dislocations indicates they are relatively mobile and rapidly swept out, leaving behind elongated screw segments. The yield behaviour is therefore governed primarily by the motion of the remaining screw dislocations, drawing many parallels to the behaviour of bcc metals at low temperatures \cite{Christian1983, Vitek2008}. 

The term \acf{KWL} is commonly used to describe these cross-slipped configurations. Crucially this phenomenon is a consequence of the ability of the APB to exist with a lower energy on the $\{010\}$ planes, \cite{Paxton1998, Liu2014, Vamsi2021}, which can be rationalised by the elimination of unfavourable B–B bonds when the fault shifts onto the cube plane \cite{Reed2006}.  

There are two key features of this process. First, once cross-slipped, the $a/2\langle110\rangle$ superpartials are believed to experience a substantial Peierls resistance on the non-close-packed $\{010\}$ planes. Second, the cross-slip and subsequent immobilisation are thermally activated. On this basis, increasing temperature leads to a higher rate of cross-slip immobilisation, an observation which currently underpins the available L1$_2$ yield strength anomaly models. Supporting this view is the observation under the transmission electron microscope (TEM) that the number of KWL segments increases with temperature \cite{Karnthaler1996, StatonBevan1975b, Kruml1997}.

Figure~\ref{fig:Fig3_Yield_Anomalies}(a) shows that the yield strength anomaly is also not unique to Ni$_3$Al but occurs in a range of L1$_2$ compounds. Furthermore, its magnitude is strongly composition dependent, with compounds such as Ni$_3$Ge and Ni$_3$Si exhibiting dramatically stronger anomalies. One particularly striking example of composition-dependent anomalies can be observed in the quasi-binary Ni$_3$Ge-Fe$_3$Ge system, which exhibits a continuous transition from anomalous to normal temperature dependence \cite{Suzuki1980, Liu2005}. L1$_2$ phases have also been observed in high entropy alloy systems \cite{He2016}. These materials are of particular interest as the multicomponent compositional space provides an opportunity to tune the anomalous yielding properties \cite{Yang2018}. 

In most L1$_2$ compounds, anomalous yielding extends to very low temperatures -- it has been reported to extend down to as low as 77\,K in Ni$_3$Al \cite{Mulford1973}. However, compounds such as Co$_3$Ti, Co$_3$(Al,W) \cite{Okamoto2011}, and Pt$_3$In show the opposite trend, with anomalous behaviour emerging only at elevated temperatures and conventional temperature dependence at low temperatures. The former systems are of particular technological interest as they form the basis of the $\gamma'$ phase in Co-based superalloys \cite{Sato2006}. The observation of composition dependent yield anomalies remains an important phenomenon that must be explained by any complete theory of anomalous yielding. 

Finally, Figure~\ref{fig:Fig3_Yield_Anomalies}(b) also shows that yield anomalies are not universal among L1$_2$ compounds. Understanding the conditions under which yield anomalies occur remains vital for the development of design criteria for new L1$_2$ precipitate-strengthened alloys for high-temperature use.

\begin{figure*}[t]
    \centering
    \includegraphics[width=0.8\linewidth]{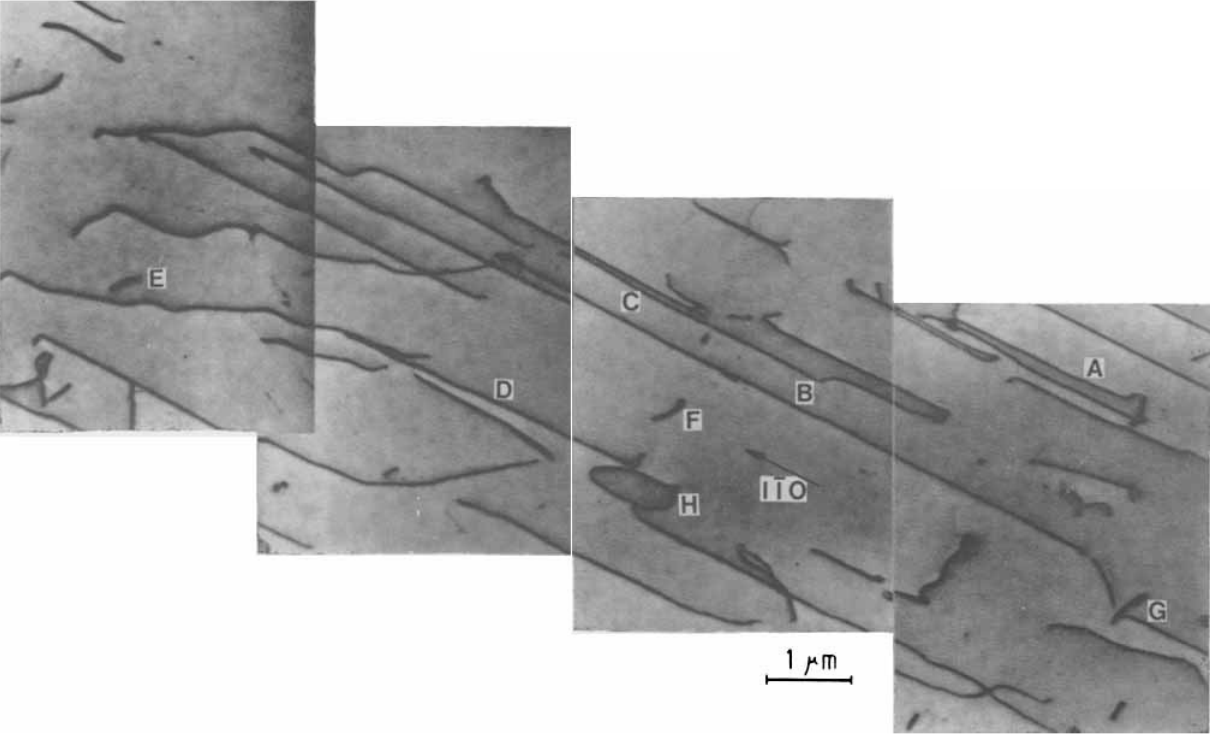}
    \caption{Characteristic post-mortem deformation microstructure of an L1$_2$ intermetallic in the anomalous yielding regime. Bright-field (111) micrograph of an $[\bar{1}32]$-oriented Ni$_3$(Al,Ti) single crystal deformed at room temperature, showing characteristic (111) anomalous slip features such as long screw dislocations and labelled screw (A-D) and edge (E-G) dipoles. Reproduced with permission from \cite{StatonBevan1975b}.} 
    \label{fig:Fig4_Deformation_Microstructure}
\end{figure*}

The prototypical example is Pt$_3$Al, which above room temperature exhibits a relatively athermal yield strength. Early atomistic work suggested that this behaviour may arise from high APB energies and/or unstable faults that favour SISF dissociation and thereby suppress cross-slip \cite{Tichy1986a, Tichy1986b}. However, recent TEM studies by Okamoto \textit{et al}. \cite{Okamoto2013, Okamoto2014} found APB dissociation in Pt$_3$Al without evidence of SISF dissociation, although cross-slip still did not occur. Similar interpretations have been proposed for Al$_3$Ti \cite{Wu1994a, Wu1994b}, though SISF dissociation appears to be significant only at cryogenic temperatures. The situation is similarly unsettled for Co$_3$Ti \cite{Veyssiere1996}, while in Co$_3$(Al,W) which exhibits analogous temperature-dependent behaviour to Co$_3$Ti, recent TEM observations indicate that dislocations remain APB-coupled across the investigated range \cite{Okamoto2011}. Recent first-principles-based work similarly does not support SISF dissociation in these compounds \cite{Zelin2026}. In general, the origin of the absence of anomalous yielding in these compounds remains unresolved.

\section{Characteristic features of anomalous yielding in \texorpdfstring{L1$_2$}{L12} intermetallics}
\label{section4}
\subsection{Post-mortem deformation microstructures}
\label{subsec:tem_features}
\begin{figure}[t]
    \centering
    \includegraphics[width=1.0\linewidth]{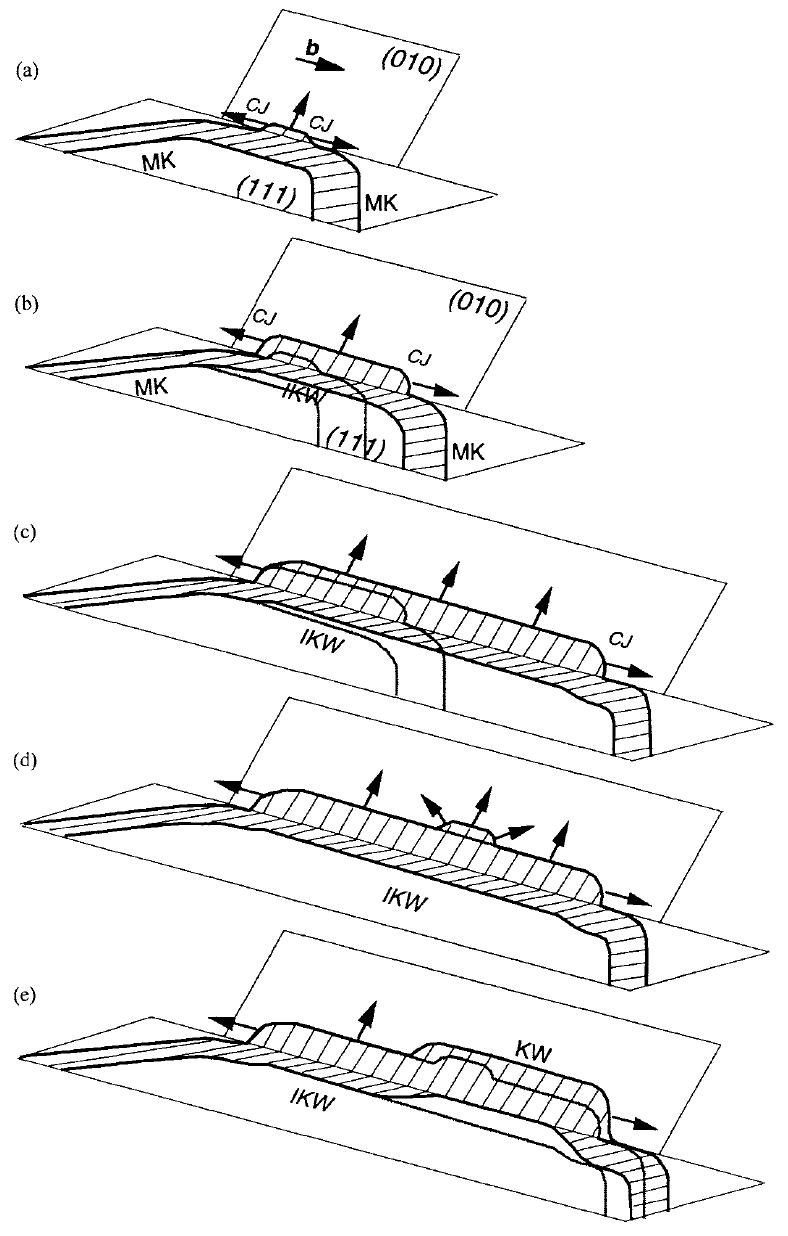}
    \caption{Schematic model, adapted from Veyssière and Saada \cite{Veyssiere1996}, illustrating the sequential steps in the formation of a Kear--Wilsdorf lock. At each stage, the configuration from the preceding step is superimposed for clarity. The abbreviations used are: IKW, incomplete Kear--Wilsdorf lock; KW, complete Kear--Wilsdorf lock; CJ, closing jog; MK, macrokink.}
    \label{fig:Fig5_Veyssiere_Saada_Model}
\end{figure}

While an increase in flow strength with temperature is the most commonly observed manifestation of anomalous yielding, it is also accompanied by a number of other characteristic features. The seminal observations of Staton-Bevan \textit{et al}. \cite{StatonBevan1975b} in Figure~\ref{fig:Fig4_Deformation_Microstructure} demonstrates several of these. The most striking feature is the long lengths of straight dislocation segments aligned along the screw orientation, corresponding to \acp{KWL}. Often these segments can be observed in an incompletely formed state \cite{Bontemps1990, Korner1992}, which can be rationalised via the three-dimensional diagrams of Veyssiere and Saada \cite{Veyssiere1996}, reproduced in Figure~\ref{fig:Fig5_Veyssiere_Saada_Model}. In this model, cross-slip is assumed to nucleate on part of the leading superpartial and extends rapidly via the lateral motion of the closing jog (CJ) segments on $(010)$. At this stage only the leading superpartial has cross-slipped onto the $(010)$ plane, while the trailing partial remains on the primary $(111)$ plane, creating an APB across both planes. 

\begin{figure*}[ht]
    \centering
    \includegraphics[width=0.70\linewidth]{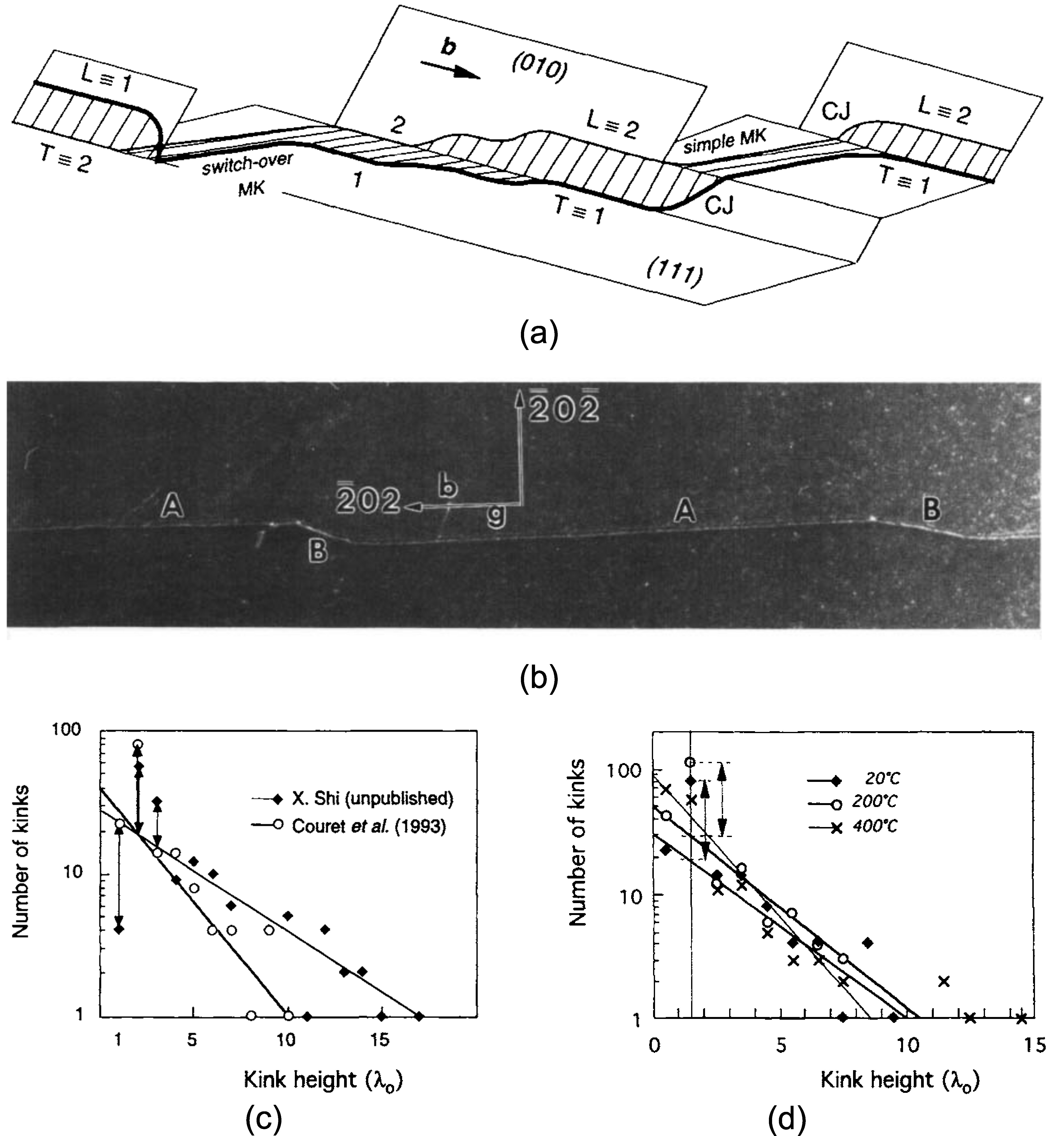}
    \caption{Macrokink structures and their height distributions. (a) Schematic of the two macrokink (MK) structures, adapted from Veyssiere and Saada~\cite{Veyssiere1996}. In the simple MK, superpartial 2 leads on both sides of the junction, whereas in the switch-over MK the leading and trailing superpartials (2 and 1) exchange order. 
    (b) TEM image of a kinked screw dislocation viewed along the $[010]$ zone axis. Region A shows the splitting of a screw superdislocation in the cross-slip plane, while the kinks labeled B appear edge-on, dissociated on the (111) plane~\cite{Bontemps1990}. (c) Room-temperature MK height distributions in Ni$_3$Ga, \cite{Couret1993}, and Ni$_3$(Al,Hf), \cite{Veyssiere1996}, measured in units of APB widths in the octahedral plane, $\lambda_0$. (d) Temperature-dependence of the MK height distribution in Ni$_3$Ga, \cite{Couret1993}. Figures are reproduced with permission from \cite{Veyssiere1996, Bontemps1990}.}
    \label{fig:Superkinks}
\end{figure*}

The Kear--Wilsdorf locks in Figure~\ref{fig:Fig4_Deformation_Microstructure} are also frequently interconnected by mixed dislocation segments on $(111)$, termed superkinks (SKs) or macrokinks (MKs). These may be classified as either simple or switch-over kinks \cite{Bontemps1990, Veyssiere1996}, depending on whether the ordering of the superpartial is preserved or not at the kink junction (Figure~\ref{fig:Superkinks}(a)). Their mobility is of particular importance to the interpretation of anomalous yielding. Several authors have proposed that, given an initial distribution of superkink heights, $n(h)$, yielding occurs when the applied stress becomes sufficient to bow out these segments and generate new mobile dislocations. Establishing whether superkinks are mobile under yielding conditions is therefore central to evaluating this mechanism. 

One means of assessing superkink mobility is through their height distributions. As discussed by Caillard and Couret \cite{Caillard1996}, if $v_F$ is the free-flight velocity of the glissile configuration and $t$ is the time spent in that state before a cross-slip event occurs, then the superkink height $h$ is given by:
\begin{equation}
    h=v_Ft
\end{equation}
If $p$ is the probability per unit time of a cross-slip event, and these events are assumed to be independent, then the number of superkinks of height $h$ follows an exponential law:
\begin{equation}
    n(h)=n_0 \exp(-pt)=n_0 \exp(-ph/v_F)
\end{equation}
This is confirmed experimentally by the post-mortem kink-height distributions, $n(h)$, measured by Couret \textit{et al}. \cite{Couret1993} in Figure~\ref{fig:Superkinks}(d). 

An important assumption underlying this interpretation is that superkinks remain relatively immobile after their formation. As demonstrated by the discrete dislocation models of Chrzan and Mills\cite{Mills1992}, if  superkinks were able to glide, the tail ends of the distributions would be skewed by coalescence and annihilation of kinks of different heights. Experimental observations provide mixed evidence regarding this mobility. At low temperatures ($20-200^\circ$C), Couret \textit{et al}. \cite{Couret1993} reported distributions dominated by kinks of a particular sign, which is indicative of significant coalescence and annihilation. On the contrary, the post-mortem observations of Rentenberger and Karnthaler \cite{Rentenberger2003} show that a number of the superkinks comprise of short segments on $(010)$, which has been linked to a strong cusping effect \cite{Veyssiere1996} that may restrict their mobility. A further, often overlooked consideration is the mobility of the CJ segments themselves, whose structure is equivalent to short edge segments lying on the $(010)$ plane. At elevated temperatures these dislocations have been observed to dissociate into complex Lomer-Cottrell lock configurations \cite{Sun1991}. The mobility of the CJ segments is critical to determining whether superkinks glide or bow out under and applied stress. 

In addition to KWLs and superkinks, dipolar arrangements are also commonly observed in the post-mortem slip bands \cite{Korner1991, StatonBevan1975b, Kruml1997} (Figure~\ref{fig:Fig4_Deformation_Microstructure}). Two types of dipolar arrangements have been identified in the work of Shi \textit{et al}. \cite{Shi1995}: the first comprising a series of short aligned edge dipoles, and the second consisting of long lengths of screw dipoles. Both configurations maybe reasonably rationalised via incomplete dislocation cross-slip and annihilation processes \cite{Sun1996}. A related cross-slip debris is the formation of so-called antiphase boundary (APB) tubes, which refers to enclosed regions displaced by $\vec{R}=\frac{1}{2}\langle110\rangle$ relative to the surrounding lattice \cite{Chou1982, Chiu2003}. The key properties of APB tubes can be summarised as follows \cite{Chiu2003}:
\begin{itemize}
\item APB tubes are generated during deformation under single or multiple slip conditions.
\item They appear as long, rectilinear features aligned with the primary screw dislocation direction.
\item The density of APB tubes is often significantly higher than that of screw dislocations.
\item The length of APB tubes is typically much greater than the average length of a Kear--Wilsdorf (KW) segment.
\end{itemize}
These characteristics have also motivated interpretations involving incomplete cross-slip annihilation and jog-dragging processes \cite{Hirsch2003, Chiu2003}, although a detailed discussion of the proposed mechanisms is beyond the scope of this review. 

Whilst these dislocation debris have been linked to an effective exhaustion mechanism at high temperatures \cite{Rentenberger2008, Jumonji1996}, they seem more plausibly linked with work hardening \cite{Hazzledine1992, Shi1996APBTubes}. In support of this interpretation, recent in-situ TEM heating experiments \cite{Osmundsen2022} show that APB tubes and edge dipoles both anneal out in Ni$_3$Al well below T$_p$. Thus they are unlikely to account for the origin of the yield strength anomaly itself. On the contrary, their disappearance correlates with a drop in the work hardening rate (WHR) at yield \cite{Couret1993, Veyssiere1996, Matterstock1997}. This interpretation is tentative, however, as WHRs are known to exhibit a significant orientation dependence \cite{StatonBevan1983}. 

\subsection{Slip trace \& in-situ observations}
\label{sec:slip_trace_in-situ}
The active slip systems during deformation can be identified by the traces left by dislocations as they emerge at the surface. Early optical microscopy studies established the broad picture: below $T_\text{p}$, deformation is governed by $\langle110\rangle\{111\}$ octahedral slip, with traces becoming shorter, more diffuse, and more uniformly distributed as temperature increases, while above $T_\text{p}$, primary cube slip dominates \cite{Thornton1970, StatonBevan1975a, Takeuchi1973, Lall1979}.

High-resolution in-situ imaging of slip traces can be achieved using atomic force microscopy (AFM) \cite{Michel2014, Bonneville2008, Fikar2004} and scanning tunnelling microscopy (STM) \cite{Michel2014, Bonneville2008, Fikar2004}. Upon increasing temperature mean-slip trace lengths are observed to decrease rapidly, while traces formed during the initial stage of straining do not evolve with further deformation \cite{Michel2014}. Both observations are consistent with a rapid thermally activated exhaustion mechanism confined to individual slip planes. More recently, STM has also been used to resolve double cross-slip events via the $(010)$ plane \cite{Coupeau2020}. In these experiments, cross-slip distances less than $2\delta$ were never observed, suggesting the existence of a minimum elementary cross-slip distance. Moreover, cross-slip distances greater than the `APB width' on $(010)$ were also never observed; therefore once formed complete KWLs do not unlock. Consistent with the AFM observations, both the frequency and length of these double cross-slip events also increases with temperature.

\begin{figure*}[ht]
    \centering
    \includegraphics[width=0.85\linewidth]{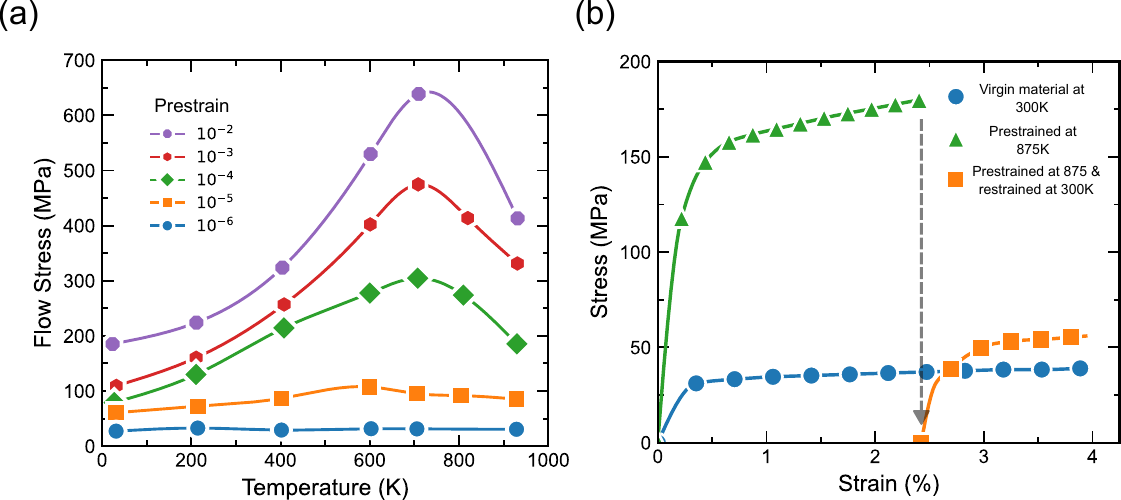}
    \caption{Influence of strain and pre-straining on the anomalous yielding effect. (a) Flow stress of polycrystalline Ni$_3$Al as a function of temperature measured at various microstrains, reproduced with permission from  \cite{Thornton1970}. (b) Effect of a high temperature prestrain on the room temperature yielding behaviour of a binary Ni-rich Ni$_3$Al single crystal oriented $\langle001\rangle$, reproduced with permission from \cite{Dimiduk1995}.}
    \label{fig:Fig7_Prestraining}
\end{figure*}

In-situ experiments have also been combined with weak beam TEM to resolve the motion of individual dislocations in thin foils. According to Molenat and Caillard \cite{Molenat1991, Molenat1994}, at low temperature dislocations undergo distinct jerky jump process: either a double cross-slip event, termed an ``APB jump'', or complete unlocking followed by glide over a variable distance before locking again, termed a ``variable-distance jump''. At elevated temperatures, dislocation motion was found to occur in bursts, during which dislocations multiply and rapidly glide on multiple parallel $(111)$ slip planes. Once locked these dislocations are rarely observed to unlock and resume glide. The pinning strength of the locks therefore appears to increase with  temperature. 

Some cautions must be taken when interpreting these in-situ observations. For instance, the dislocation length imaged are too short to capture characteristic features such as superkink formation and their evolution. Their interpretation is also complicated by thin-foils artefacts, include free-surface relaxation, image forces and surface-assisted cross-slip or kink nucleation \cite{Clement1991, Couret1993Insitu}. It is therefore unclear how the processes observed in these thin foils relate to those occurring in the bulk. 

\subsection{Macroscopic deformation characteristics}
Anomalous yielding in L1$_2$ intermetallics is accompanied by a number of unusual macroscopic deformation characteristics, which themselves may be classified as anomalous. We discuss here these characteristics and their implications for the mechanisms responsible for anomalous yielding. 

\subsubsection*{Strain dependence and pre-straining}
The anomalous rise in flow stress is not observed at plastic strains of $\epsilon<10^{-4}$, as demonstrated in the classical results of Thornton \textit{et al}. \cite{Thornton1970} (Figure.~\ref{fig:Fig7_Prestraining}(a)). Anomalous yielding is therefore not present in the microplastic regime, which is consistent with the suggestion that, prior to yielding, dislocations are able to glide short distances before rapidly exhausting. From this, one may expect the magnitude of the anomaly to be sensitive to the deformation history. On the contrary, as demonstrated in Figure.~\ref{fig:Fig7_Prestraining}(b), a material that is pre-strained slightly beyond yield at a higher temperature $T_1$, quenched and then reloaded at a lower temperature, $T_2$, is observed to exhibit same  yield stress as the virgin material at $T_2$ \cite{Yoo1988, Dimiduk1995, Couret1993, Shi1996}. This apparent reversibility suggests that the mechanism underlying anomalous yielding does not lead to permanent hardening. Nevertheless, TEM, micrographs \cite{Dowling1988} indicate an unusual microstructural `memory', which must be accounted for in any explanation. 

\subsubsection*{Strain-rate sensitivity and activation volume}
Anomalous yielding is associated with a very small positive strain-rate sensitivity, $\beta = \tfrac{\partial\tau}{\partial\ln\dot{\varepsilon}}$, and unusually large activation volumes \cite{Thornton1970, Bonneville1990, Ezz1994, Nabarro1996, Spatig1993}. The activation volume shows a discontinuity below T$_\text{p}$ \cite{Kruml1997}, indicating a change in the thermally-activated rate-controlling dislocation process. The mechanism of yield in this regime is thus governed by unusual, weakly rate-sensitive processes distinct from those in conventional metals \cite{Nabarro1996}. 

\begin{figure*}[ht]
    \centering
    \includegraphics[width=0.8\linewidth]{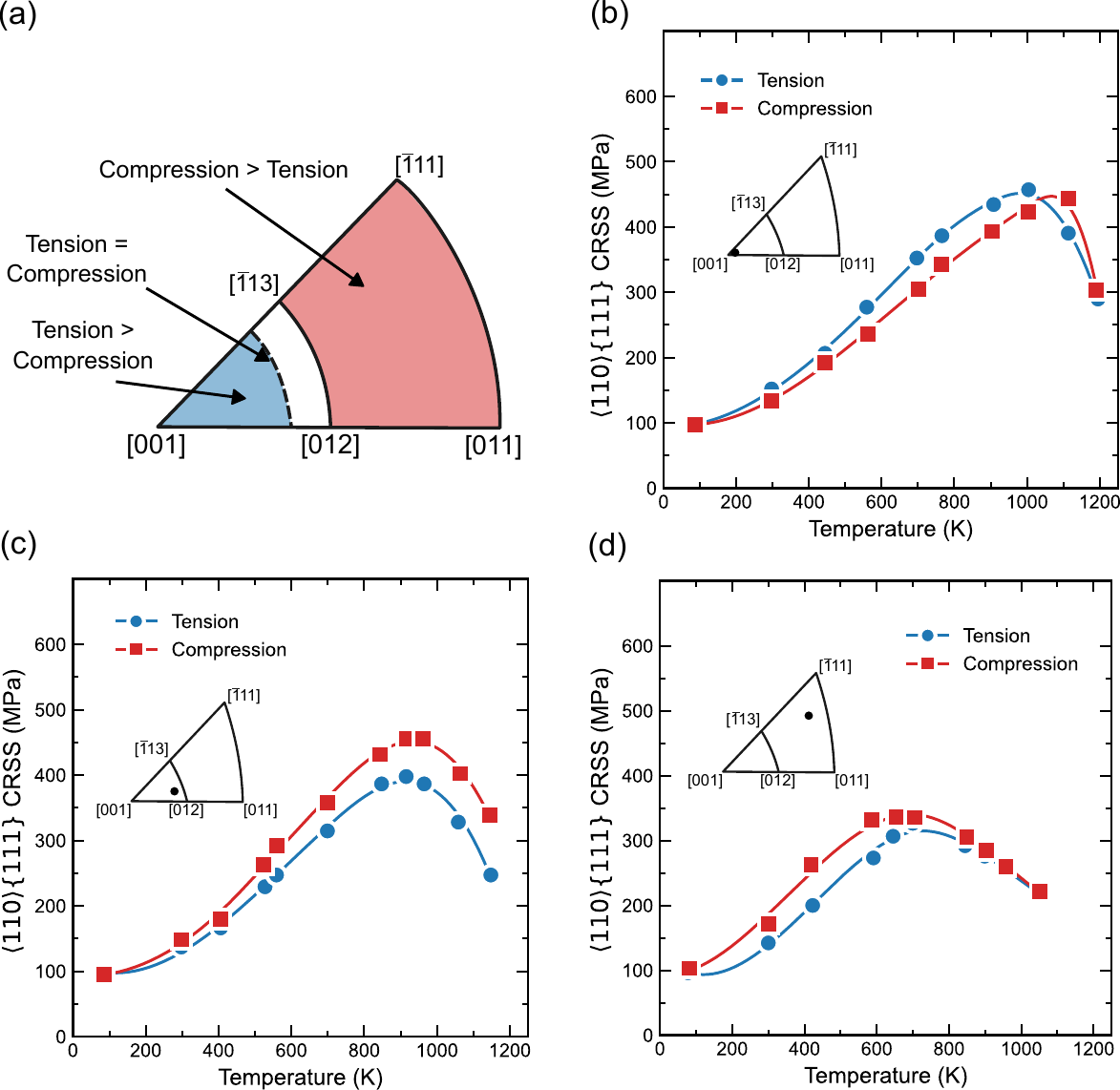}
    \caption{Orientation dependence of the yield strength asymmetry in tension and compression during anomalous yielding. (a) Schematic representation of the asymmetry properties predicted by the PPV model on a standard $[001]-[011]-[\overline{1}11]$ stereographic unit triangle. (b)--(d) Measurements of the temperature dependent CRSS for $\langle110\rangle\{111\}$ slip in both tension and compression for Ni$_3$(Al,Nb) single crystals oriented along three different orientations indicated in the insets. Reproduced with permission from \cite{Ezz1982}.}
    \label{fig:Fig8_TCA}
\end{figure*}

\subsubsection*{Work-Hardening Rates}
Extraordinarily high work-hardening rates (WHRs) are also observed at yield \cite{StatonBevan1983}. Dislocation densities are comparable to normal metals \cite{Viguier2002}, and a Taylor relation (i.e. $\tau_i \propto \sqrt{\rho}$) is not obeyed below 3\% strain \cite{Kruml2013}, implying that dislocation storage alone cannot explain this effect. A more consistent explanation appears to be that the high WHRs are a consequence of the efficient cross-slip exhaustion mechanism. This is supported by the observation of the similar temperature dependent relationships between the WHRs and dislocation exhaustion parameters, $\Delta \rho_m / \rho_{m0}$, derived from stress relaxation experiments \cite{Kruml2002, Viguier2002}. An unusual observation regarding the temperature dependencies of both quantities is that a peak is usually observed well below $T_\text{p}$ \cite{Kruml1997, Viguier2002}, coinciding with a discontinuity in measured activation volumes. Anomalous yielding may therefore be classified by low and high-temperature regimes, governed by distinct mechanisms. 

\subsubsection*{Violations of Schmid's law}
\begin{figure*}[htbp]
    \centering
    \includegraphics[width=0.9\linewidth]{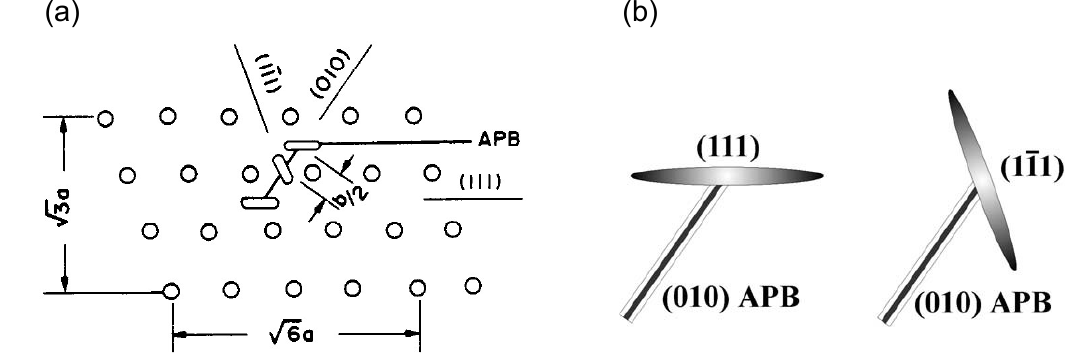}
      \caption{(a) Core configurations envisioned by the PPV model during cross-slip of the leading $1/2[10\overline{1}]$ superpartial. The oval shape indicates the core of the $1/2[10\overline{1}]$ superpartial, which spreads into alternating $(1\overline{1}1)$ and $(111)$ planes intersecting the $(010)$ cross-slip plane during cross-slip. Reproduced with permission from \cite{Paidar1984}. (b) Schematic of the two degenerate core configurations of the leading  $1/2[10\overline{1}]$ on $(010)$ as predicted by empirical potentials. Reproduced with permission from \cite{Vitek2008}.}
    \label{fig:Fig9_PPV_Atomistic}
\end{figure*}

L1$_2$ intermetallics exhibit two well documented violations of Schmid's law in the anomalous regime: first, the critical resolved shear stress (CRSS) for $\langle110\rangle\{111\}$ slip depends strongly on crystallographic orientation \cite{Takeuchi1973, Lall1979}; second, the CRSS values differ in tension and compression \cite{Ezz1982, Umakoshi1984, Ezz1987, Heredia1991}. The cross-slip model of Paidar, Pope and Vitek (PPV) provides the most successful description of this phenomena. According to this model, during cross-slip, the leading $a/2\langle110\rangle$ partial undergoes a series of core dissociations into pairs of $a/6\langle112\rangle$ Shockley partials onto $(111)$ and $(1\overline{1}1)$ planes intersecting the $(010)$ cross-slip plane (Figure~\ref{fig:Fig9_PPV_Atomistic}(a)). Therefore, the following non-Schmidian stresses may aid the cross-slip process and thus influence the yield stress \cite{Vitek1996}:  
\begin{enumerate}
    \item shear stress promoting cross-slip onto $(010)$, $\tau_{\langle1\overline{1}0\rangle\{010\}}$,  
    \item stress assisting constriction of partials on $(111)$, $\tau_{\langle112\rangle\{111\}}$,  
    \item stress aiding re-dissociation post cross-slip on $(1\overline{1}1)$, $\tau_{\langle112\rangle\{1\overline{1}1\}}$.  
\end{enumerate}

The original successes of the PPV model were its ability to predict the orientations at which the tension/compression (T/C) asymmetry vanishes: which is found to occur on a line deviated from the $[012]-[\overline{1}13]$ line, in the standard $[001]-[011]-[\overline{1}11]$ stereographic triangle, towards the [001] pole (Figure ~\ref{fig:Fig8_TCA}(a)). It also predicts that the T/C asymmetry is greatest for orientations near $[011]$. These predictions were originally confirmed in a number of  Ni$_3$Al compounds containing ternary alloying elements \cite{Umakoshi1984, Ezz1987}. 

The agreement is less certain for binary Ni$_3$Al compounds \cite{Heredia1991}, which exhibit only a minimal deviation from the $[012]-[\overline{1}13]$ orientation and similar T/C asymmetries near both $[001]$ and $[011]$. More strikingly, the results of Hirano \textit{et al}. \cite{Hirano1999} appear to suggest that the T/C asymmetry vanishes in stoichiometric Ni$_3$Al and that anisotropy of the CRSS is greatly reduced. A further peculiarity is the strong temperature dependence of the T/C asymmetry. As pointed out by Veyssiere and Saada \cite{Veyssiere1996}, the orientation of maximum asymmetry can also shift with temperature.

\subsubsection*{Creep}
The creep deformation of L1$_2$ alloys within the anomalous temperature regime typically proceeds in two distinct stages. An initial period of decreasing creep rate (primary creep), followed by an unusual period of accelerating creep (inverse creep) \cite{Schneibel1988, Rong1995}. TEM observations by Hemker \textit{et al}. \cite{Hemker1991} indicate that primary creep proceeds through the glide of $a/2 \langle110\rangle$ dislocations on $\{111\}$ planes. Remarkably, this glide occurs at stresses as low as $75\%$ of the CRSS measured at yield \cite{Hemker1992}. This observation challenges the concept of a well-defined critical stress for the activation of octahedral glide under constant strain-rate conditions. 

Inverse creep, by contrast, is characterised by the glide of cross-slipped screw dislocation on $\{010\}$ planes, exhibiting a normal temperature dependence consistent with a Peierls-like mechanism. Several studies also report a regime of steady-state creep, which appears to be distinguished by the formation of rectangular dislocation loops on $\{010\}$ and a relatively constant dislocation density, rather than the increasing density associated with inverse creep \cite{Nicholls1977, Lunt1997, Zhu1998, Cairney2003}. The conditions governing this transition remain incompletely understood, although temperature and crystallographic orientation appear to play important roles \cite{Lunt1997, Cairney2003}. Furthermore, the suppression of both inverse and steady-state creep at sufficiently low stresses challenges an interpretation based solely on a thermally-activated Peierls-like mechanism \cite{Rong1995}. 
\section{Theoretical models of anomalous yielding in \texorpdfstring{L1$_2$}{L12} intermetallics and their limitations}
\label{section6}

\subsection{Formation of Kear--Wilsdorf locks}
Since the anomalous rise in yield stress is driven by thermally activated Kear--Wilsdorf lock formation, the cross-slip activation enthalpy, $\Delta H_p$, is central to any constitutive model. Paidar, Pope and Vitek (PPV) \cite{Paidar1984} proposed one of the most detailed models of this process. Their central assumption is that cross-slip proceeds through a sequence of core constrictions and redissociations, allowing the leading $a/2\langle110\rangle$ superpartial to bypass the high energy $(010)$ glide pathway. Instead, the superpartial may progress on $(010)$ by constricting and dissociating on the alternating $(111)$ and $(1\overline11)$ planes that intersect $(010)$, as illustrated in Figure~\ref{fig:Fig9_PPV_Atomistic}. 

The PPV derivation is formulated within the framework of linear elasticity. On this basis, the transformation enthalpy, $\Delta H$, can be written as:
\begin{equation}
    \Delta H = \Delta El + W_c + E_J - \tau_{\text{cs}} blw,
\end{equation}
where $\Delta E$ is the energy difference per unit length between the planar and cross-slipped configurations. $W_c$ is the constriction energy of the two $a/6\langle112\rangle$ Shockley partials (as originally described by Escaig \cite{Escaig1968}). $E_J$ is the energy required to create a pair of jogs bounding a kink of length $l$, and width $w$, and $\tau_{\text{cs}}blw$ is the work done by the applied stress resolved onto the $(010)$. 

\begin{table*}[t]
\centering
\small
\renewcommand{\arraystretch}{1.15}
\setlength{\tabcolsep}{5pt}
 
\caption{%
  Antiphase-boundary (APB) energies on the (111) and (010) planes and complex
  intrinsic stacking-fault (CISF) energies in Ni$_3$Al-based alloys.
  Experimental values were obtained from TEM measurements at $\approx$300~K
  within linear anisotropic elasticity unless otherwise noted.
  See footnotes for abbreviations.%
}
\label{tab:Fault_Energies}
 
\begin{tabular}{
  c
  l
  >{\raggedright\arraybackslash}p{0.20\textwidth}
  S[table-format=3, table-number-alignment=center]
  S[table-format=3(2), table-align-uncertainty=true, table-number-alignment=center]
  S[table-format=3(2), table-align-uncertainty=true, table-number-alignment=center]
  S[table-format=3(2), table-align-uncertainty=true, table-number-alignment=center]
  >{\raggedright\arraybackslash}p{2.8cm}
}
 
\toprule
\multirow{2}{*}{Year} &
\multirow{2}{*}{Composition} &
\multirow{2}{*}{Technique} &
{$T$} &
\multicolumn{3}{c}{$\gamma$ (mJ\,m$^{-2}$)} &
\multirow{2}{*}{Reference} \\
\cmidrule(lr){5-7}
& & & {(K)} & {APB (111)} & {APB (010)} & {CISF} & \\
 
\midrule
\multicolumn{8}{l}{\textsc{Experimental\,---\,direct TEM measurements}}\\[2pt]
 
1991 & $\mathrm{Ni}_{0.743}\mathrm{Al}_{0.247}\mathrm{Ta}_{0.01}$  & TEM              & 300 & 237(30) & 200(25) & 352(50) & Baluc \textit{et al.}~\cite{Baluc1991,Baluc1996} \\
1993 & $\mathrm{Ni}_{0.76}\mathrm{Al}_{0.24}$                       & TEM              & 300 & 180(20) & {---}   & 206(20) & Hemker \textit{et al.}~\cite{Hemker1993}         \\
1993 & $\mathrm{Ni}_{0.771}\mathrm{Al}_{0.229}$                     & TEM$^{a}$        & 300 & 206(22) & 104(11) & {---}   & Dimiduk \textit{et al.}~\cite{Dimiduk1993}       \\
1993 & $\mathrm{Ni}_{0.758}\mathrm{Al}_{0.242}$                     & TEM$^{a}$        & 300 & 194(22) & 122(12) & {---}   & Dimiduk \textit{et al.}~\cite{Dimiduk1993}       \\
1993 & $\mathrm{Ni}_{0.741}\mathrm{Al}_{0.259}$                     & TEM$^{a}$        & 300 & 190(29) & 170(25) & {---}   & Dimiduk \textit{et al.}~\cite{Dimiduk1993}       \\
1993 & $\mathrm{Ni}_{0.755}\mathrm{Al}_{0.238}\mathrm{B}_{0.007}$   & TEM              & 300 & 173(15) & {---}   & 335(60) & Hemker \textit{et al.}~\cite{Hemker1993}         \\
1996 & $\mathrm{Ni}_{0.78}\mathrm{Al}_{0.22}$                       & TEM              & 300 & 175(15) & 104(15) & 235(40) & Karnthaler \textit{et al.}~\cite{Karnthaler1996} \\
 
\midrule
\multicolumn{8}{l}{\textsc{Experimental\,---\,Peierls--Nabarro inversion of TEM data}}\\[2pt]
 
2000 & $\mathrm{Ni}_{0.748}\mathrm{Al}_{0.219}\mathrm{Hf}_{0.033}$ & PN & 300 & 300(25) & 250(25) & 460     & Kruml \textit{et al.}~\cite{Kruml2000} \\
2002 & $\mathrm{Ni}_{0.76}\mathrm{Al}_{0.24}$                       & PN & 300 & 176(11) & 135(18) & 206(27) & Kruml \textit{et al.}~\cite{Kruml2002} \\
2002 & $\mathrm{Ni}_{0.75}\mathrm{Al}_{0.25}$                       & PN & 300 & 195(13) & 160(20) & 236(29) & Kruml \textit{et al.}~\cite{Kruml2002} \\
2002 & $\mathrm{Ni}_{0.74}\mathrm{Al}_{0.26}$                       & PN & 300 & 219(17) & 184(16) & 277(49) & Kruml \textit{et al.}~\cite{Kruml2002} \\
 
\midrule
\multicolumn{8}{l}{\textsc{Computational\,---\,first-principles}}\\[2pt]
 
2016 & Ni$_3$Al & EMTO-CPA  & 0 & 211     & 112     & {---}   & Gorbatov \textit{et al.}~\cite{Gorbatov2016} \\
2018 & Ni$_3$Al & DFT (PBE) & 0 & 172     & {---}   & 187     & Rao \textit{et al.}~\cite{Rao2018}           \\
2021 & Ni$_3$Al & DFT (PBE) & 0 & 189     & 107     & {---}   & Vamsi \textit{et al.}~\cite{Vamsi2021}       \\
2023 & Ni$_3$Al & DFT (PBE) & 0 & 200     & 110     & 216     & Xu \textit{et al.}~\cite{Xu2023,Xu2024}      \\
2026 & Ni$_3$Al & DFT (PBE) & 0 & 197     & 129     & 215     & Zelin \textit{et al.}~\cite{Zelin2026}       \\
 
\midrule
\multicolumn{8}{l}{\textsc{Computational\,---\,empirical potentials}}\\[2pt]
 
1990 & Ni$_3$Al & EAM (FS)     & 0 & 226 & 53  & 189 & Vitek \textit{et al.}~\cite{Vitek1990}          \\
1996 & Ni$_3$Al & EAM (VC)     & 0 & 142 & 83  & 121 & Parthasarathy \textit{et al.}~\cite{Parthasarathy1996} \\
2004 & Ni$_3$Al & EAM (Mishin) & 0 & 252 & 80  & 202 & Mishin \textit{et al.}~\cite{Mishin2004}        \\
 
\midrule
\multicolumn{8}{l}{\textsc{Computational\,---\,thermodynamic}}\\[2pt]
 
2014 & Ni$_3$Al & CALPHAD & 300 & 235 & {---} & {---} & Crudden \textit{et al.}~\cite{Crudden2014} \\
 
\bottomrule
 
\multicolumn{8}{p{\dimexpr\textwidth-2\tabcolsep\relax}}{%
  \footnotesize
  \raggedright
  $^{a}$No image correction applied.\\
  \textbf{Abbreviations:}
  TEM\,=\,transmission electron microscopy;
  PN\,=\,Peierls--Nabarro;
  DFT\,=\,density functional theory;
  PBE\,=\,Perdew--Burke--Ernzerhof~\cite{Perdew1996};
  EAM\,=\,embedded-atom method;
  VC\,=\,Voter--Chen;
  FS\,=\,Finnis--Sinclair;
  EMTO-CPA\,=\,exact muffin-tin orbitals with coherent potential approximation;
  CALPHAD\,=\,calculation of phase diagrams;
  {---}\,=\,not reported.
}\\
 
\end{tabular}
\end{table*}

The central prediction of the PPV model is that the activation energy for cross-slip is governed by the formation of an initial metastable lock of height $b/2$ --- a configuration commonly referred to as a `PPV lock'. Following this, the driving force for cross-slip, $\Delta E$, can be derived accounting for elastic anisotropy \cite{Yoo1986}:
\begin{equation}
\Delta E =
\frac{b_a}{2}
\left[
\frac{\gamma_{\mathrm{APB}}^{(111)}}{\sqrt{3}}
\left(1 + f\sqrt{2}\right)
- \gamma_{\mathrm{APB}}^{(010)}
\right],
\label{eq:deltaE}
\end{equation}
where
\begin{equation}
f = \frac{\sqrt{2}(A - 1)}{A + 2}, 
\qquad
A = \frac{2C_{44}}{C_{11} - C_{12}}.
\end{equation}
Here, $b_a$ is the Burgers vector of the $a/2\langle 110\rangle$ superpartials, 
$\gamma_{\mathrm{APB}}^{(111)}$ and $\gamma_{\mathrm{APB}}^{(010)}$ are the APB energies on the
$(111)$ and $(010)$ planes, respectively, and $C_{ij}$ are the elastic stiffness constants. 

Cross-slip is considered to occur spontaneously when
\begin{equation}
    \frac{\gamma_{\mathrm{APB}}^{(010)}}{\gamma_{\mathrm{APB}}^{(111)}}<\frac{1+f\sqrt{2}}{\sqrt{3}}.
\end{equation}
The activation enthalpy for PPV lock formation, corrected for anisotropic elasticity \cite{Vamsi2017}, is:
\begin{equation}
\Delta H_p =
\frac{K_s b_a^3}{2\pi}
\left[
W_c + \frac{1}{4}
- \sqrt{\frac{\pi \Delta E}{K_s b_a^2}}
\right]
\label{eq:deltaHp},
\end{equation}
with
\begin{equation}
W_c =
\frac{1.1}{8}
\sqrt{\frac{5K_e - K_s}{3K_s}}
\frac{d_{\mathrm{CISF}}}{b}
\sqrt{\ln\left(\frac{d_{\mathrm{CISF}}}{b}\right)},
\end{equation}
and
\begin{equation}
    d_{\mathrm{CISF}} = \frac{K_s k b^2}{8\pi\gamma_{\mathrm{CISF}}},
\end{equation}
where $K_s$ and $K_e$ are the screw and edge energy coefficients obtained from the Stroh formalism \cite{Stroh1958}, and
\begin{equation}
k=\left(1-\frac{K_e}{3K_s}\right).
\end{equation}

\subsection{Measurements of planar fault energies}

The cross-slip barrier depends strongly on the APB energy ratio, $\gamma_{\text{APB}}^{(010)}/\gamma_{\text{APB}}^{(111)}$ and on the CISF energy, $\gamma_{\text{CISF}}$. These quantities are commonly derived indirectly by measuring dissociation widths under the weak-beam TEM technique. 

An important consideration in this approach is the role of image-shift artefacts. Principally, the intensity maxima in weak-beam images may deviate from the true superpartial positions due to overlap of their displacement fields \cite{Cockayne1969}. Image-shift corrections may be estimated through image simulations. The linear anisotropic formulation of Schaublin and Stadelmann \cite{Schaublin1993} is most widely used. As noted by Schoeck and Puschl \cite{Schoeck1997}, CISF widths are often on the order of a few $b$, close to the limits of linear elasticity theory. To address this uncertainty, an alternative Peierls-Nabarro-based approach has also been established for extracting CISF energies. A final point of note is that prior to the work of Douin \textit{et al.} \cite{Douin1986}, APB energies were commonly calculated using results from isotropic elasticity, which results in an underestimation of the actual fault energy.

Table~\ref{tab:Fault_Energies} contains recent experimental APB and CISF energies for binary and selected non-binary compositions. Although compositional effects are possible, much of the scatter in the binary Ni$_3$Al measurements is likely a reflection of the experimental measurement uncertainty. For $\gamma_{\text{APB}}^{(111)}$ widths, Dimiduk \textit{et al}. \cite{Dimiduk1993} estimated this to be on the order of $\pm 8\%$ to $\pm 12\%$. For $\gamma_{\text{APB}}^{(010)}$, the strong lattice friction may also inhibit dislocations from attaining their equilibrium width after unloading. 

Ab-initio calculations, made within the framework of density functional theory (DFT), provide a complementary approach with significantly reduced scatter (Table~\ref{tab:Fault_Energies}). A limitation of this approach is the challenge of incorporating finite-temperature effects, which is rarely done. The recent work of Xu \textit{et al}. \cite{Xu2023, Xu2024}, provides some important clarifications, demonstrating whilst the temperature dependence of $\gamma_{\text{CISF}}$ is negligible, APB energies may be strongly affected by magnetic interactions (up to \SI{50}{\milli\joule\per\meter\squared} between \SIrange{0}{900}{\kelvin}). Nevertheless, the ferromagnetic approximation appears to be fairly reasonable as indicated by the good agreement between experiment and first-principles calculations in Table~\ref{tab:Fault_Energies}. 

Compared with TEM, first principles calculations also allow compositional effects to be more easily isolated. The work of Chen \textit{et al}. \cite{Chen2022} demonstrates the strong influence of Hf, Ti, Ta and Nb additions on $\gamma_{\text{APB}}^{(111)}$ \cite{Chen2022}. However, the interpretation of the influence of alloying additions on the anomaly is not straightforward, as both Ta and Nb have almost analogous effects on $\gamma_{\text{CISF}}$ \cite{Rao2018}. This may be rationalised by the fact that the energetics of both faults are dominated by the introduction of unfavourable Al-Al bonds \cite{Zelin2026}. The influence of alloying on the APB and CISF may therefore be difficult to decouple. 

The addition of Hf and Ta, however, provides an interesting case study. Both elements are known to significantly strengthen the anomaly \cite{Kruml1997}, yet, as demonstrated in Table~~\ref{tab:Fault_Energies}, they have relatively little influence on the APB energy ratio, while substantially increasing $\gamma_{\text{CISF}}$. Directly, this provides strong evidence for the role of the CISF energy in governing cross-slip. 

\subsection{Atomistic simulations}
The interpretation of the formation of a Kear--Wilsdorf lock as a core related transformation, as envisaged by PPV, emphasises the importance of the dislocation core structure during cross-slip. In an atomistic model, the atoms at the dislocation core are allowed to evolve to a ground state from an initial `elastic’ estimate according to an `interatomic potential' function. The role of the interatomic potential function, as the name suggests, is to describe the interaction energy between a set of N atoms. Traditionally, this has been achieved using empirical functions of the interatomic pairwise distances (pair potentials) and atomic densities (embedded atom potentials) fitted to reproduce key properties such as elastic constants and fault energies \cite{Yamaguchi1982, Farkas1988, Vitek1990, Wen1998, Vitek2008}. 

In the classical work of Yamaguchi \textit{et al}. \cite{Yamaguchi1982}, pair potentials were used to examine $\tfrac{a}{2}\langle 110 \rangle$ screw superpartial cores in L1$_2$ compounds. For the potential set C1-M, which best represents Ni$_3$Al, the $\tfrac{a}{2}[10\overline{1}]$ superpartial core on the $(010)$ plane can adopt two degenerate spreading configurations (Figure~\ref{fig:Fig9_PPV_Atomistic}(b)), corresponding to dissociation into intersecting $(111)$ or $(1\bar{1}1)$ planes depending on the assumed elastic centre. These core structures are consistent with HREM observations \cite{Crimp1989} and similar works employing more sophisticated empirical potentials \cite{Farkas1988, Vitek1990, Wen1998, Vitek2008}.

Atomistic models for the cross-slip process have also been developed \cite{Parthasarathy1996, Ngan2004, Xu2024b}. In the work of Ngan \textit{et al}. \cite{Ngan2004}, nudged elastic band calculations were used to evaluate the minimum energy pathways during cross-slip. According to their calculations, the formation of the PPV lock was found to be unstable except under unphysically large Escaig stresses. Calculations within the Peierls-Nabarro framework also appear to indicate an instability of the assumed PPV lock configuration \cite{Schoeck1994}. 

In the Peierls--Nabarro or recently developed semi-discrete variational Peierls--Nabarro (SVPN) model \cite{Schoeck1999, Hu2025}, the glide plane is treated as the interface between two elastically deformed half crystals. A functional for the energy in terms of the misfit distribution along the glide plane, $\delta(x_i)$, can be written down as:
\begin{equation}
    E[\delta(x_i)]=E_{\text{el}}[\delta(x_i)] + \sum_i\gamma(\delta(x_i))\Delta x_i
\end{equation}
where $E_{\text{el}}[\delta]$ represents the contribution due to the elastic strain field of the misfit, which is evaluated at discrete lattice planes at positions, $x_i$, and spacing, $\Delta x_i$, and $\Sigma_i\gamma(\delta(x_i))\Delta x_i$ represents an interfacial energy term that arises due to misfitting bonds across the interface, also evaluated at discrete lattice planes. Locally this term can be described by the $\gamma$-surface quantity \cite{Vitek1968}, which can be fitted to a relatively small number of DFT calculations \cite{Zelin2026}. An equilibrium misfit distribution, $\delta(x_i)$, can then be determined which describes the dislocation core structure along the glide plane.

Recently, this approach was used to investigate the influence of different L1$_2$ compositions on screw dislocation core structures along the $(111)$ glide plane prior to cross-slip \cite{Zelin2026}. Although DFT estimates of the PPV activation enthalpies (Equation~\ref{eq:deltaHp}) and driving forces (Equation~\ref{eq:deltaE}) reveal a lack of chemical transferability across different L1$_2$ compositions with respect to the anomaly strengths, Peierls--Nabarro simulations reveal a strong correlation of the anomaly strength with the APB and CISF stabilities on the $\gamma$-surface. For compounds such as Ni$_3$Ge and Ni$_3$Si, which exhibit some of the strongest anomalies (Figure~\ref{fig:Fig3_Yield_Anomalies}(a)), the increased relative instability of the APB and CISF faults results in increasingly constricted dislocation cores. These core structures are expected to aid the cross-slip process through increased elastic repulsion. 

While the Peierls--Nabarro model provides a scalable framework for investigating compositional effects, it currently remains limited to two dimensions. Atomistic models, by contrast, naturally capture the three-dimensional nature of cross-slip. However, in Ni$_3$Al, empirical interatomic potentials tend to predict unphysically large cross-slip barriers, which is likely a result of their limited functional form and inability to generalise across different fault energies \cite{Ngan2004, Mishin2021}. 

\begin{figure*}[htbp]
    \centering
    \includegraphics[width=1.0\linewidth]{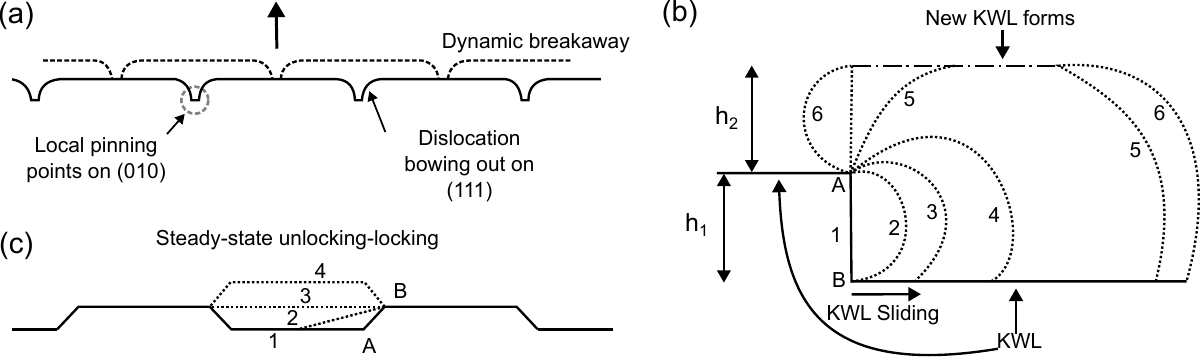}
    \caption{Proposed mechanisms of the yield stress anomaly in L1$_2$ intermetallics. (a) Point-pinning model, highlighting the expansion of glissile segments connecting localized cross-slipped segments \cite{Hirsch1992}. (b) Superkink expansion model, in which pre-existing superkinks with heights ($h > h_c$) expand to form new glissile segments. (c) Steady-state locking–unlocking model proposed by Hirsch \cite{Hirsch1992}, emphasizing the continuous unlocking of existing Kear–-Wilsdorf locks (KWLs) through the bypass of interconnected glissile superkink segments.}
    \label{fig:Fig_YSA_Models}
\end{figure*}

An alternative approach is to train a machine learning model on DFT data to predict the interatomic potential energy surface. Recent developments in this field now enable machine learning interatomic potentials to be developed with near-quantum mechanical accuracy \cite{Deringer2019}, while retaining the relatively low computational cost of an empirical potential. In the work of Xu \textit{et al}. \cite{Xu2024b} a moment tensor potential was developed to simulate the unlocking of incomplete Kear--Wilsdorf locks, successfully reproducing key experimental observables from the in-situ straining experiments of Molénat and Caillard \cite{Molenat1991}, including APB jumps and variable jump distances. 

\subsection{Theories of anomalous yielding}

The following sequence of events may be deduced from the characteristic features of anomalous yielding in Section~\ref{section4}. Prior to yielding, mobile dislocations present in the as-received microstructure may glide small distances before rapidly exhausting. Macroscopic yielding is determined by the condition at which the rate of remobilisation of mobile dislocation length is equal to the rate of exhaustion. While the latter is most certainly related to Kear--Wilsdorf locking, a range of models have been proposed for the former step, which we discuss here. 

\subsubsection{Local Pinning Models}
Takeuchi and Kuramoto proposed one of the earliest models for the anomalous increase in yield strength \cite{Takeuchi1973}. They assumed that, during dislocation glide, cross-slip may result in the formation of local pinning points. If cross-slip remains local on the timescale of dislocation glide, then the adjoining glissile segments may bowout and athermally release the local pinning points. In this picture, yield therefore occurs when the rate of pinning equals the rate of unpinning, a process known as dynamic breakaway (Figure~\ref{fig:Fig_YSA_Models}(a)). 

The key result is that the flow strength follows an exponential law:
\begin{equation}
\tau_y \propto \exp{\left(-\frac{\Delta H_p}{3k_\mathrm{B}T} \right)}
\end{equation}
where $\Delta H_p$ is the stress-dependent activation enthalpy for cross-slip. In the later work of PPV \cite{Paidar1984}, this was taken to be equivalent to that given in Equation~\ref{eq:deltaHp}.

A limitation of the original model is that, after breakaway, screw dislocations are assumed to move as glissile segments with a free flight velocity, $V_0\propto\tau$. The characteristic low strain-rate sensitivity can only be recovered at unrealistically low mobile dislocation densities, $\rho_m$  \cite{Hirsch1992}. This problem was resolved by Vitek and Sodani \cite{Vitek1991}, who showed that if breakaway is also controlled by a large thermally activated unpinning step, $\Delta H_u$, then the average dislocation velocity, $V$ and thus strain rate, $\dot{\epsilon}$ can be written down as:
\begin{equation}
\dot{\epsilon}\propto \exp{\left(-\frac{\Delta H_u}{k_\mathrm{B}T}\right)}
\end{equation}
This modification leads to a logarithmic dependence on strain-rate, recovering the small-strain rate sensitivities.

Despite this advance, the most significant criticism of the model remains the assumption that, once nucleated, cross-slip remains localised. Although this may be justified if glissile segments bow out and prevent lateral spreading of the cross-slipped segment, it is not consistent with the formation of long lengths of locked screw dislocations during in-situ experiments \cite{Molenat1991}. Also problematic, is the assumption of a dynamic breakaway condition, which does not account for the glide of $a\langle110\rangle\{111\}$ dislocations below $\tau_y$ under creep conditions~\cite{Hemker1992}. 

\subsubsection{Superkink Models}
The implicit assumption of the local pinning model is that the closing jog segments are immobile relative to the advancement of the expanding glissile segments. If the reverse is true then it is possible for an existing cross-slip segment on $(010)$ to expand laterally as envisioned in the model of Veyssiere and Saada (Figure~\ref{fig:Fig5_Veyssiere_Saada_Model}). In this scenario, long lengths of the dislocation rapidly immobilise and dynamic breakaway can no longer be envisioned. 

An alternative view emphasises the role of extended superkinks observed in the post-mortem microstructures. In the model of Demura \textit{et al}. \cite{Demura2007}, an existing superkink of height $h_1$ expands when the applied stress exceeds the line-tension criterion (Figure~\ref{fig:Fig_YSA_Models}(b)):
\begin{equation}
\tau = \frac{\mu b_a}{h_1}.
\end{equation}
where $\mu$ is the shear modulus, $\tau$ is applied shear stress, and $b_a$ is the superpartial Burgers vector. As the superkink expands, the released segment travels a distance
\begin{equation}
h_2 = \frac{V_0}{f},
\end{equation}
where $V_0 = \tau b_a/B$ is the free-flight velocity, with $B$ denoting the drag coefficient, and $f = f_0 \exp(-\Delta H_p/k_BT)$ is the cross-slip frequency. Hence
\begin{equation}
h_2 = \frac{\tau b_a}{fB}.
\end{equation}
Yielding becomes self-sustaining when the newly generated superkink is just large enough to expand, so that $h_1 = h_2=h_c$. This gives
\begin{equation}
\tau_y = \sqrt{\mu f B}
\end{equation}
The physical implication is that below yield, the generated superkinks are too short to trigger further multiplication, so existing superkinks are exhausted faster than new effective sources are created. The main strength of this model is its consistency with microstructural observations.

Because the yield stress is set by a critical kink height, the strain-rate sensitivity depends primarily on the sliding (unlocking) of the Kear--Wilsdorf lock required for kink widening (Figure~\ref{fig:Fig_YSA_Models}(b)). Similar to the modifications of Vitek and Sodani, a small strain-rate sensitivity is recovered if this unlocking contains a large athermal component \cite{Demura2007, Sun1997}.

The model also naturally accommodates both microplasticity and creep. If an initial distribution of kink heights exists within the microstructure, kinks with heights greater than $h_c$ will expand first. At low applied stress, the corresponding $h_2$ remains too small to generate new superkinks, so the available sources are progressively exhausted. Only when the stress rises to the critical value for a particular superkink height, $h_c = h_2$, can multiplication occur \cite{Shi1996}. Under creep conditions, mobile kinks below $h_c$ may also coalesce to form new sources, so the gradual exhaustion of this process leads naturally to the decreasing creep rate observed during primary creep \cite{Chrzan1996}.

Demura's model \cite{Demura2007} assumes that the kink at point A is strongly pinned whereas at B the KW lock is able to slide (Figure~\ref{fig:Fig_YSA_Models}(b)), resulting in a widening of the superkink. Hirsch has proposed a related model, in which the key distinction appears to be that, rather than sliding at point B, the expanding superkink may bypass the lock resulting in an unlocking sequence (Figure~\ref{fig:Fig_YSA_Models}(c)). Due to the complexity of the model, many of the details are omitted presently though the interested reader is directed to Hirsch's original work \cite{Hirsch1992}. The key result is that yielding occurs through a steady state balance of locking and unlocking events. 

Unsurprisingly, the form is therefore similar to that originally suggested by TK, \begin{equation}
\tau_y \propto \left[H^\ast - kT \ln\!\left(\frac{\dot{\epsilon}_0}{\dot{\epsilon}}\right)\right]^{1/3}
\exp\!\left(-\frac{\Delta H_p}{3k_BT}\right).
\end{equation}
where $H^*$ collects the largely athermal unlocking terms. In contrast to TK's model where unlocking is completely athermal, here, a small thermal component is added back in recovering the small strain-rate sensitivity.

The main drawback to superkink-based models is the assumption concerning the mobility of the superkink sections, for which the experimental evidence is contradictory (Section~\ref{subsec:tem_features}). Furthermore, whether expansion or bypassing occurs depends on the mobility of the closing jog segments which connect the glissile superkink to the KW lock, about which little is known. 

\subsubsection{Double cross-slip models}
If cross-slip rapidly extends along the dislocation line, then the dislocation lines may also glide via a series of repeated locking and unlocking events. This is supported by the in-situ observations of Section~\ref{sec:slip_trace_in-situ}, which demonstrate that, at least at low temperatures, incomplete locks may dynamically unlock through double-cross slip. Dislocations therefore glide in a jerky motion. 

Building on this idea, Caillard and Paidar \cite{Caillard1996a} proposed a detailed model in which yielding corresponds to the stress required to unlock a sufficient number of cross-slipped screw dislocations. In their description, the leading cross-slipped dislocations exhibit a distribution of cross-slip distances, $w$, spanning incomplete locks up to the maximum distance associated with a complete Kear--Wilsdorf lock. The unlocking stress, $\tau_p$, are shown to be given by:

\begin{equation}
\tau_{\text{p}}^{\text{c}}(w\sim0) = \frac{\gamma_{\text{APB}}^{(111)}}{b} \left[ 1 - \frac{\gamma_{\text{APB}}^{(010)}}{\gamma_{\text{APB}}^{(111)}} \frac{1 + 2/A}{3^{1/2}} \right]
\end{equation}
for small cross-slip distances, whereas for complete Kear--Wilsdorf locks:
\begin{equation}
\tau_{\text{p}}^{\text{c}}(w\sim\lambda_{\text{c}}) = \frac{\gamma_{\text{APB}}^{(111)}}{b} \left[ 1 - \frac{\gamma_{\text{APB}}^{(010)}}{\gamma_{\text{APB}}^{(111)}} \frac{1}{3^{1/2}} \right]
\end{equation}
These values represent upper and lower bounds for the unlocking strength. 

A yield anomaly follows from the assumption that, as temperature increases, the average cross-slip distance $w$ increases, leading to stronger locks. This suggestion is supported by the increasing distance of double cross-slip events observed during in-situ STM experiments \cite{Coupeau2020}. In a follow-up paper, Caillard discusses how a number of observations such as strain-rate insensitivity and flow stress reversibility may also be accommodated for in this model \cite{Caillard1996b}. A key limitation of this model is that the strength of the incomplete Kear--Wilsdorf locks remain largely unverified. It is therefore unclear whether a lock may be bypassed via an alternative mechanism in the bulk before double cross-slip occurs.

\subsubsection{Discrete dislocation dynamics simulations}
The proposed yield strength models contain a number of contradictory assumptions regarding the dynamics of lock formation and the pathways by which they are unlocked and/or bypassed. Discrete dislocations dynamics (DDD) modelling has emerged as a useful approach to test the consequences of these assumptions. In this model dislocations lines are decomposed into discrete interacting line segments subject to applied stress, line tension, elastic interactions, and lattice friction. In contrast to atomistic models, which are generally limited to simulations of straight dislocations on short timescales \si{\pico\second}--\si{\nano\second}, DDD permits arbitrary dislocation configurations to be studied on the mesoscale \cite{Boioli2022}.

Assuming cross-slip occurs through local point pinning events (Figure~\ref{fig:Fig_YSA_Models}(a)), Mills and Chrzan \cite{Mills1992} demonstrated that under constant loading, long lengths of characteristically kinked screw dislocations may form. This result arises from correlated pinning between neighbouring sites. Their work also showed that clustered pinning does not necessarily cause immediate exhaustion, since superkinks may still form between pinned regions and contribute to plastic flow if they remain mobile.

More advanced simulations incorporating temperature-dependent unlocking stresses \cite{Devincre1997}, three-dimensional dislocation motion \cite{Devincre1999, Madec2013, Yang2014}, and strain-rate-controlled conditions have since been able to reproduce the characteristically high work-hardening rate, strain-rate insensitivity, and burst-like unlocking events seen during in-situ experiments, provided unlocking stresses are sufficiently high and kink mobility is constrained.

The main drawback of the DDD approach is that it currently relies on phenomenological rules to describe cross-slip, unlocking, and other core-level processes that cannot be captured within a continuum framework. Whether locking remains restricted locally or not is dependent on the mobility of the CJ segments, which is yet to be answered. Computational cost also restricts simulations to isolated dislocations, whereas collective interactions are likely to play an important role.

\begin{figure*}[!t]
    \centering
    \includegraphics[width=0.95\linewidth]{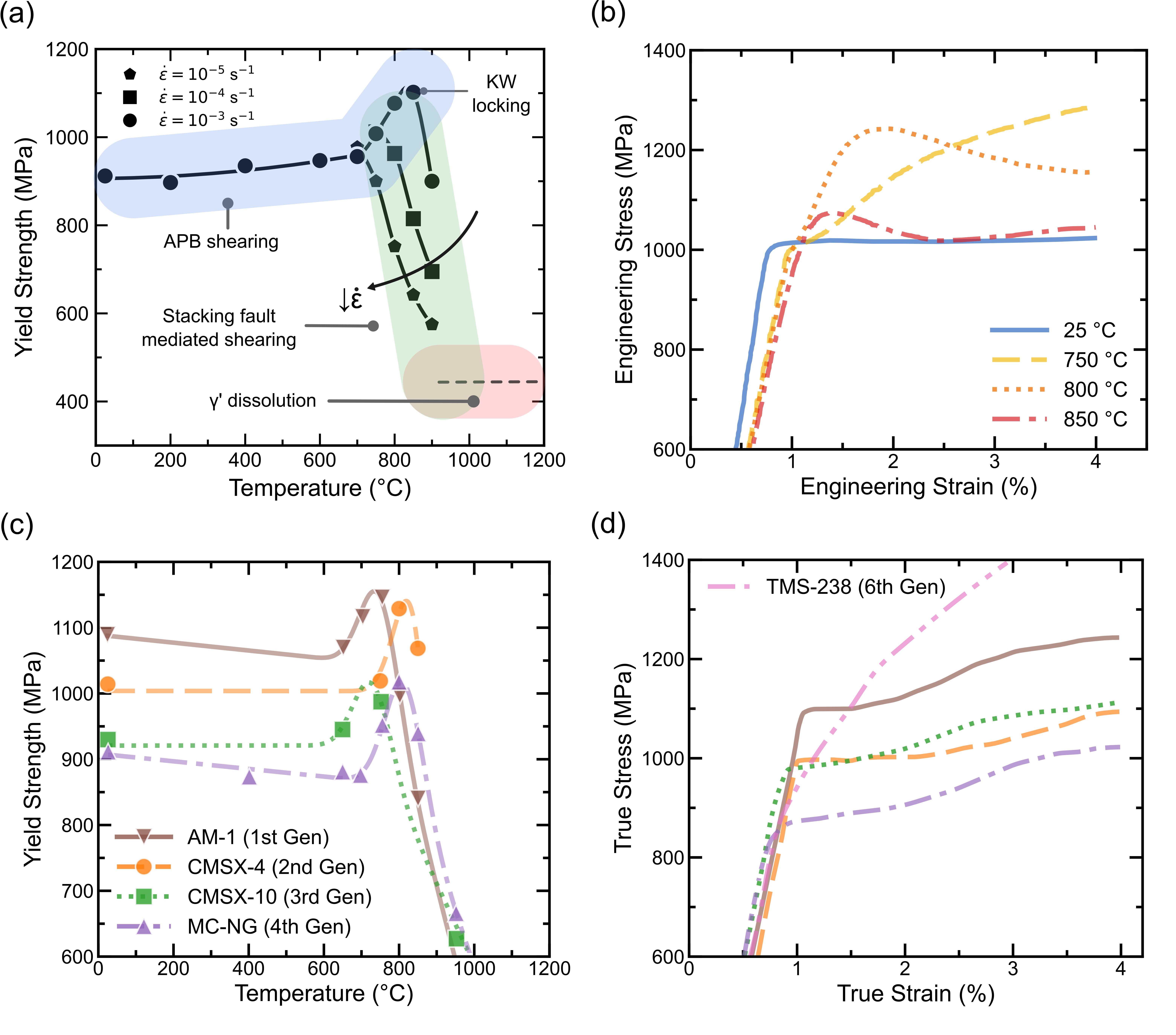}
    \caption{Temperature-dependent mechanical behaviour of single crystal Ni-based superalloys. (a) Temperature-dependent 0.2\% offset yield strengths of CMSX-4, with `proposed' deformation mechanisms in each regime. (b) Corresponding engineering stress-strain curves at $\dot{\epsilon}=$\qty{1e-3}{\per\second}. Data reproduced with permission from \cite{Miquel2026}. (c) Influence of single crystal superalloy generation on the temperature dependent 0.2\% offset yield strength curves ($\dot{\epsilon}=$\qty{1e-3}{\per\second}). Data reproduced with permission from \cite{Caron2011, Li2024} and, for CMSX-4, courtesy of M.Z. Miquel. (d) True stress-true strain curves corresponding to the alloys in (c) at $650^\circ$C \& $\approx\dot{\epsilon}=$\qty{5e-4}{\per\second}, with the sixth generation TMS-238 included for comparison. Data reproduced with permission from \cite{Mansoz2023}.}
    \label{fig:Fig11_Two_phase}
\end{figure*}

\section{Rationalisation of the high-temperature strengths of single-crystal Ni-based superalloys}

The review has so far considered anomalous yielding primarily in the context of single-phase $\gamma'$ alloys. However, in the technologically important Ni-based superalloys, the $\gamma'$ phase exists as discrete precipitates ($\sim$\qtyrange[range-phrase = {--}, range-units = single]{100}{500}{\nano\metre}), smaller than the typical Kear--Wilsdorf lock length ($\sim$\SI{1}{\micro\meter}). In this section, we review the consequences of this on the origin and breakdown of the anomalous yielding effect in the two-phase Ni-based superalloys. Since anomalous yielding is not a general feature of low $\gamma'$ volume fraction polycrystalline superalloys we focus here on the deformation characteristics of the high $\gamma'$ volume fraction single crystal superalloys. 

\subsection{Temperature-dependent yield responses}

The temperature-dependent yield strength curve of a single crystal Ni-based superalloy (CMSX-4) is presented in Figure~\ref{fig:Fig11_Two_phase}(a). In contrast to bulk L1$_2$ intermetallics, which exhibit an anomalous strengthening from temperatures as low as $\sim77$K (Section~\ref{section3}), the temperature-dependent yield response of the single crystal superalloy is largely athermal up to $\sim650^\circ$C~($923$~K), before a high-temperature anomalous yielding regime is observed \cite{Shah1984, FellerKniepmeier1996, Caron2011}. With regards to the latter, the response is similar to that observed in compounds such as Co$_3$Ti, Co$_3$(Al,W) and Pt$_3$In (Section~\ref{section3}). 

The transition between the athermal and anomalous regimes is accompanied by distinct changes in the shape of the engineering stress-strain curves at yield (Figure~\ref{fig:Fig11_Two_phase}(b)) \cite{Copley1972, FellerKniepmeier1996, Miquel2026}. At low temperatures ($25^\circ$C), yield is characterised by a `classical plateau'. However, at the transition to anomalous yielding ($750^\circ$C) strong work hardening is observed, consistent anomalous yielding in L1$_2$ intermetallics. Concurrently, this effect appears to coincide with the development of a significant ductility trough \cite{Wahl2016}. Upon further increasing to the peak of the anomalous yielding regime ($800^\circ$C), the strong work hardening is superseded by the development of a strain softening effect. 

At low temperatures, microscopic observations indicate that deformation is usually concentrated in narrow bands \cite{ScheunemannFrerker1992, Mansoz2023}. This effect arises from the relatively low dislocation sources in the initial microstructure \cite{Pollock2002}. Nevertheless, during the microyielding regime, $a/2\langle110\rangle$ type dislocations can be observed to multiply and rapidly fill up the $\gamma$ channels \cite{Pollock1992}, resulting in significant dislocation activity prior to macroscopic yielding \cite{WangKoh2023, Mansoz2024}. 

The movement of dislocations in the $\gamma$ channels prior to yielding is strongly influenced by the development of large anisotropic misfit stresses that arise due to the lattice parameter mismatch between the $\gamma$ and $\gamma'$ phases \cite{Muller1992}. Under the application of a $500$~MPa tensile stress, FEM simulations \cite{Chang2018} indicate that large resolved shear stresses ($450$~MPa) may develop in the horizontal $\gamma$ channels relative to the vertical ones ($50$~MPa). Treating the propagation of dislocations in the $\gamma$ channels as a Frank-Read type event, the yielding of the $\gamma$-channels can be approximated by $\tau_{\text{FR}}=\mu b/d$, where $\mu$ is the shear modulus, $b$ is the Burgers vector and $d$ is the channel width along the $\langle110\rangle$ direction. For CMSX-3 Pollock and Argon \cite{Pollock1992} estimate $\tau_{\text{FR}}\approx166$~MPa, which means that sufficient dislocation activity may be present in the $\gamma$ channels prior to yield. This analysis, however, ignores the strong work hardening contribution (i.e. back stresses) that would be expected as the narrow $\gamma$ channels fill up.

This effect is pronounced in the recently developed sixth-generation TMS-238 alloy. Its high Re and Ru contents, which partition strongly to $\gamma$, produce an unusually large negative misfit ($\approx -0.6\%$), and fine $\gamma'$ precipitates separated by narrow channels \cite{Bandorf2026}. As a result, plasticity initiates in the $\gamma$ phase at relatively low applied stresses. Yield in these alloys is controlled by the penetration of dislocations through the $\gamma$ channels. The high Re and Ru contents also lower the stacking fault energy in $\gamma$, which results in a strong work hardening response at yield, in place of the classical plateau (Figure~\ref{fig:Fig11_Two_phase}(d)) \cite{Mansoz2024}. 

Nevertheless, for most single crystal superalloys the coherency stresses appear to play only a secondary role in determining the yield strengths in the athermal regime \cite{Bandorf2026}. Bandorf \textit{et al}. \cite{Bandorf2026} measured the constrained lattice mismatch of fourteen alloys spanning five generations and found only a weak correlation between the resulting coherency stresses and the 0.2\% yield stress at $650^\circ$C.  This provides strong evidence that while the properties of the $\gamma$ channels may govern the onset of plasticity, macroscopic yielding is controlled by shearing of the $\gamma'$ precipitates \cite{Milligan1987, ScheunemannFrerker1992, Caron2011, WangKoh2023, Mansoz2023, Parsa2024}. 

\subsection{Origin of the high-temperature yield strength anomaly}
\begin{figure*}[htbp]
    \centering
    \includegraphics[width=0.85\linewidth]{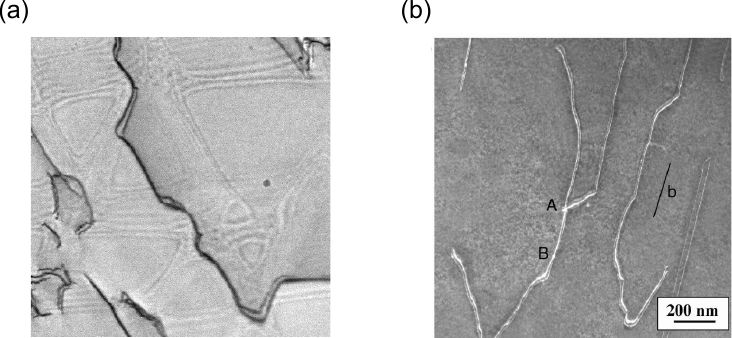}
    \caption{Comparison of dislocation loop morphology in a single-crystal Ni-based superalloy and an L1$_2$ intermetallic. (a) Bright-field TEM image of a dislocation loop shearing through a series of $\gamma'$ precipitates in CMSX-4 deformed at $750^\circ$C, $\dot{\epsilon}=$\qty{1e-3}{\per\second}. Courtesy of C.M.F. Rae. (b) Weak-beam TEM image of $[110]$ superdislocations in the $(001)$ cross-slip plane of Ni$_3$Ga deformed at 673K. Reproduced with permission from \cite{Conforto2005}. Both micrographs are shown at the same scale.}
    \label{fig:Fig12_Dislocation_Loops}
\end{figure*}

The resistance of $\gamma'$ to shearing is usually attributed to the relatively high energy cost of the nucleation of an antiphase boundary ($\sim150-300$~mJm$^{-2}$). Using a CALPHAD based ising model, Crudden \textit{et al} \cite{Crudden2014} demonstrated that the yield strengths of a number of single crystal superalloys can be correlated to their compositionally dependent, $\gamma_{\text{APB}}^{(111)}$ energies. This principle can also be observed by comparing the temperature dependent yield strengths of the 1st to 4th generation single crystal superalloys (Figure~\ref{fig:Fig11_Two_phase}(c)). Across these alloys, improvements in the high temperature creep strengths was achieved by an increase in the Re contents, which concomitantly results in a systematic decrease in the athermal yield strengths. Caron \textit{et al}. \cite{Caron2011} have demonstrated that these trends correlate with a simultaneous decrease in Ta and Ti contents of the $\gamma'$ phase, which are known to strongly raise the APB energy. 

Whilst APB shearing may account for the athermal responses at low temperatures, an alternative mechanism is needed to account for the anomalous yielding regime. Typically, this is attributed to the activation of Kear--Wilsdorf locking \cite{Sun1988, FellerKniepmeier1996, WangKoh2023, Parsa2024} that is commonly seen in the single phase compounds, however there are significant differences in the observed configurations. Figure~\ref{fig:Fig12_Dislocation_Loops} demonstrates dislocation loops expanding in a Ni-based superalloy (a) and Ni$_3$Ga (b). Whereas dislocations in Ni$_3$Ga lock over significant lengths interconnected by superkinks, those in the Ni-based superalloy are linked by dissociated segments bowing through the $\gamma$ matrix. 

\begin{figure*}[!t]
  \centering
  \includegraphics[width=0.95\textwidth]{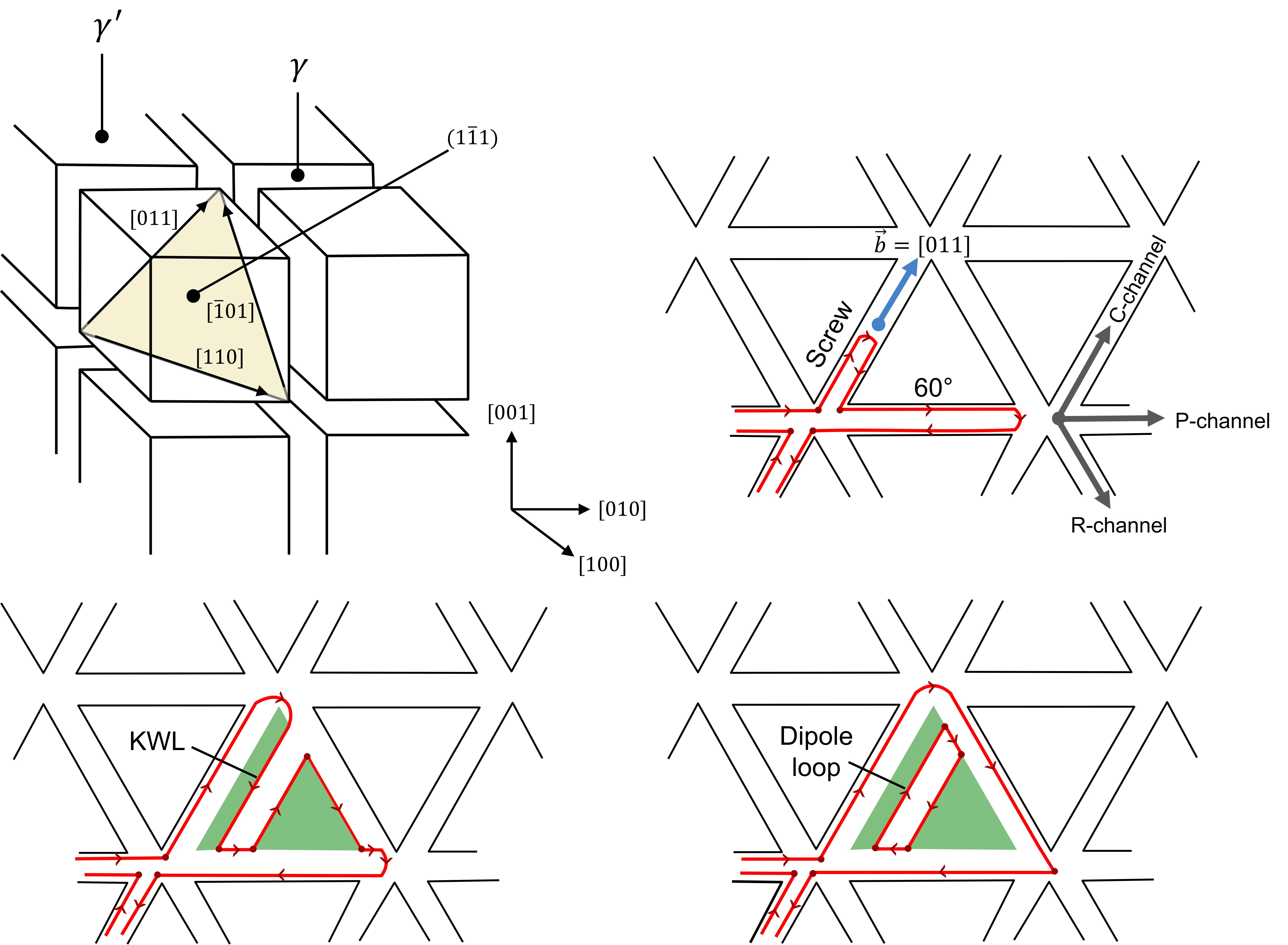}
  \caption{Evidence of Kear--Wilsdorf locking in two phase superalloys. Penetration of $\gamma'$ via the preferential expansion of an a$[011](1\overline{1}1)$ dislocation loop from the C -- and R -- $\gamma$ channels (see main text for details). At the $\gamma/\gamma'$ interface, 60\unit{\degree} and screw oriented segments form. During shearing of the $\gamma'$ the screw segments cross-slip into Kear--Wilsdorf locks (KWLs). The continued expansion of the glissile 60\unit{\degree} segments results in the formation of a screw dipole loop. Figure is adapted with permission from \cite{ScheunemannFrerker1992, Rae2007}.}
\label{fig:Fig13_Two_phase_dipoles}
\end{figure*}

The evidence of Kear--Wilsdorf locking in $\gamma'$ has thus far only been provided indirectly via the observation of screw dislocation dipole configurations, which are dissociated onto $(010)$ \cite{Sun1988, ScheunemannFrerker1992, Rae2022}. The formation of these loops is shown schematically in Figure~\ref{fig:Fig13_Two_phase_dipoles}, adapted from the work of Scheunemann-Freker \textit{et al}. \cite{ScheunemannFrerker1992} and the suggestions of \cite{Rae2022}. For a single crystal favourably oriented for $[011](1\overline{1}1)$ slip (for instance misoriented slightly from $[001]$) an expanding dislocation loop (comprised of a pair of $a/2[011]$ superpartials; not shown here for clarity) in the $\gamma$-matrix glides preferentially in the P and C-channels due to the stress field induced by $\gamma/\gamma'$ misfit. Along the P-channels dislocations are brought into screw orientation as a result of the $\gamma/\gamma'$ interface. Once the loop enters the $\gamma'$ precipitate they are favourably oriented for cross-slip. The advancement of the glissile neighbouring $60$\unit{\degree} segments results in the formation of sessile screw dipole loops in $\gamma'$. 

A key question is therefore whether these configurations contribute to the magnitude of the yield strength. In the single-phase L1$_2$ compounds, Kear--Wilsdorf locking results in the exhaustion of mobile dislocation length, giving rise to the anomalous rise in flow stress. However, according to the model proposed in Figure~\ref{fig:Fig13_Two_phase_dipoles}, the adjoining glissile segments would appear to bypass the lock leaving behind a dipole loop. Though such debris may contribute to the strong post yield work hardening response in this regime, it is not clear how they influence yield. 

As a final point of contention, a tension-compression asymmetry of the yield strength, similar to that observed in the L1$_2$ intermetallics, has also hisotrically been linked to the activation of Kear--Wilsdorf locking \cite{Shah1984, Heredia1986, Miner1986}. However, Tsuno \textit{et al}. \cite{Tsuno2008} have recently demonstrated that this effect is strongly-composition dependent for $[001]$ oriented single crystals. Whereas, a strong tension-compression asymmetry is observed in the early generation PWA1480 alloy, the tensile and compressive yield strengths of CMSX-4 and TMS-75 are similar at all temperatures. In PWA1480, the asymmetry is demonstrated to be clearly linked to the formation of microtwins \cite{Yamashita2006, Tsuno2008} (Section~\ref{subsec:breakdown}). A tension-compression-asymmetry is therefore not, on its own, evidence of Kear--Wilsdorf locking in the two-phase superalloys.

\subsection{Breakdown of the anomalous yielding effect}
\label{subsec:breakdown}

\begin{figure*}[!t]
    \centering
    \includegraphics[width=0.95\linewidth]{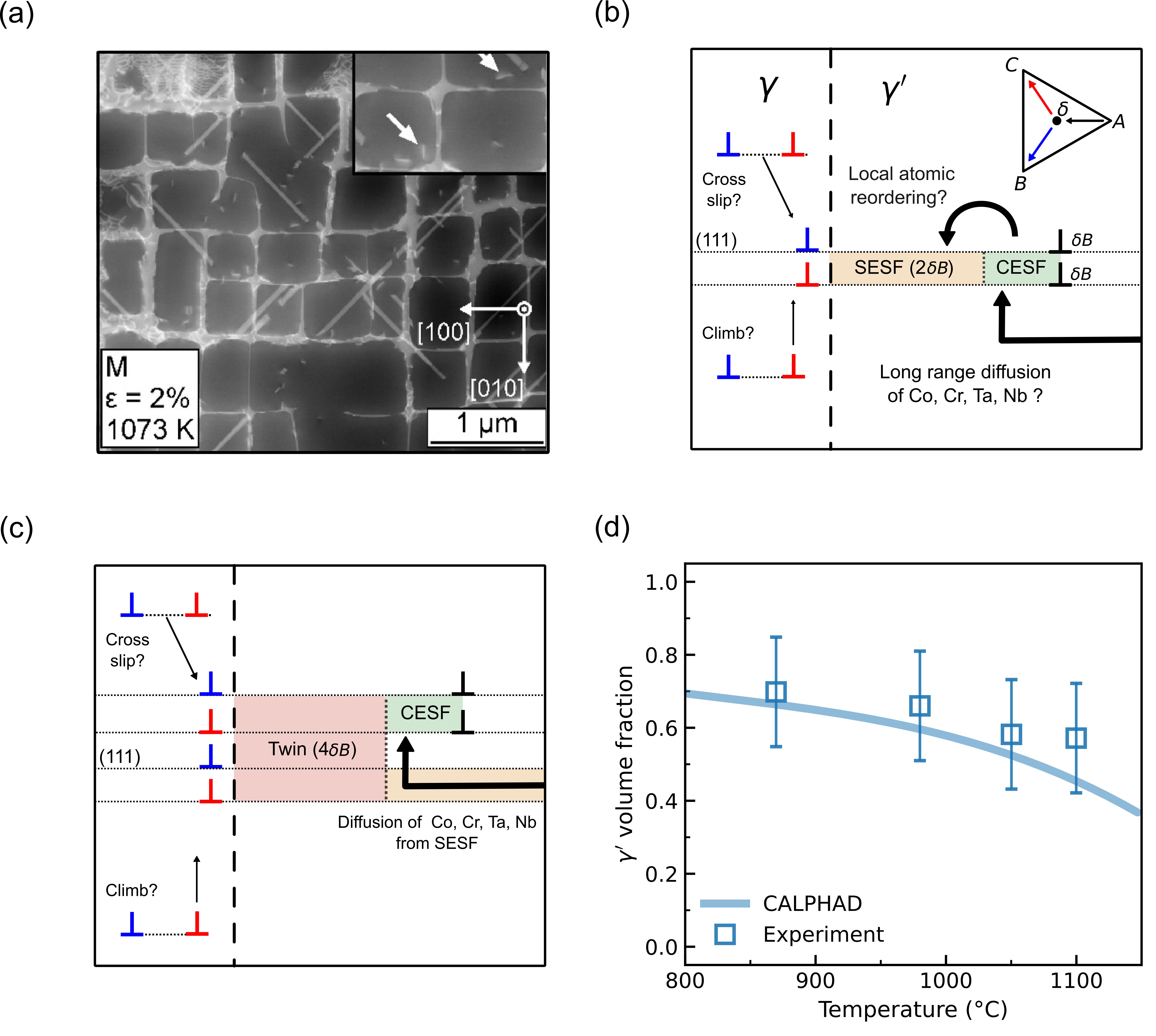}
    \caption{Mechanisms of the breakdown of the anomalous yielding effect in Ni-based superalloys. (a) Formation of stacking faults in $\gamma'$ in the breakdown regime ($1073$K) of a single crystal Ni-based superalloy (ERBO/1) interrupted at $2\%$ plastic strain. (b) Formation model of an SESF, inspired by Smith \textit{et al}. \cite{Smith2017}. Two unlike $a/2\langle110\rangle$ matrix dislocations react at the $\gamma/\gamma'$ interface resulting in the formation of pairs of like-sign $a/6\langle112\rangle$ Shockley partials on adjacent $(111)$ planes. Their penetration into $\gamma'$  results in the formation of a high-energy CESF-2 fault, which converts to a low energy SESF by local atomic reordering or segregation of heavy alloying elements \cite{Smith2017}. (c) The passage of further partials on neighbouring planes transform the SESF into a microtwin, which thickens of by the diffusion of segregated alloying elements along the SESF \cite{Barba2017}. (d) Dissolution of the $\gamma'$ volume fraction at elevated temperatures \cite{Fleischmann2015}.}
    \label{fig:Fig14_Breakdown}
\end{figure*}

At first glance, Figure~\ref{fig:Fig1_Beardmore}(b)  suggests that the high temperature softening of the $\gamma/\gamma'$ alloy is determined by the behaviour of the bulk Ni$_3$Al phase. Whilst this is usually associated with a transition to cube glide in bulk Ni$_3$Al, unambiguous evidence of this mechanism in the two-phase superalloys is sparse \cite{Clement1991, Bettge1999}. Instead, the breakdown is more consistently associated with the formation of SISF and SESF faults inside the $\gamma'$ precipitates (Figure~\ref{fig:Fig14_Breakdown}(a)) --- of the type commonly reported under creep conditions \cite{Kolbe2001, Knowles2003, Barba2020}. 

Although the formation mechanisms of these faults are complex, the SESF provides a useful illustrative example (Figure~\ref{fig:Fig14_Breakdown}(b)). HREM studies have shown that its leading edge comprises paired $a/6\langle112\rangle$ Shockley partials on adjacent planes \cite{Vorontsov2012, Karpstein2024}. It was Kolbe \cite{Kolbe2001} who first pointed out that this configuration results in a two-layer complex extrinsic stacking fault (CESF-2) at the leading edge. Consequently, a vacancy-mediated ring-like atomic reordering mechanism \cite{Kovarik2009} has been proposed to explain its transformation into an SESF. The thickening of such configurations via the further nucleation of subsequent SESFs can also result in the formation of distinctive microtwin configurations (Figure~\ref{fig:Fig14_Breakdown}(c)) \cite{Knowles2002, Kovarik2009}. 

Due to the high relative energy costs of the complex stacking faults \cite{Rao2018}, a significant nucleation barrier is associated with the formation of stacking faults inside the $\gamma'$ precipitates. Recent high-resolution STEM-EDX and atom-probe tomography studies have shown that these faults are strongly enriched in solute \cite{Kontis2024, Titus2015, Barba2018}. Along the SESF, segregation of Co, Ta, Nb and Ti stabilises a local structure consistent with the $\mathrm{D0}_{24}$-$\eta$ phase. Consequently, the SESF formation (from CESF-2) has been interpreted as a local phase transformation \cite{Smith2015}. A similar argument has been made for the SISF formation in terms of the metastable $\mathrm{D0}_{19}$-$\chi$ phase \cite{Smith2019}. It has therefore been proposed that the relatively high-energy leading faults configuration may be stabilised by the long-range diffusion of heavy alloying elements at elevated temperatures \cite{Smith2017, Barba2017}. As such, stacking-fault shear may be considered a displacive-diffusive type transformation. 

The formation of stacking faults also involves the reaction of dissimilar dislocations at the $\gamma/\gamma'$ interface on adjacent $\{111\}$ planes \cite{Smith2016} (Figure~\ref{fig:Fig14_Breakdown}(b)). The characteristic `zig-zag' dislocations observed in the horizontal $\gamma$ channels prior to yield \cite{Carry1975, Pollock1992} provide strong evidence that such configurations may arise from frequent cross-slip events. However, the formation of misfit driven interfacial dislocation networks at high temperatures under creep conditions also hints at the possibility of climb-assisted reorganisation \cite{Lasalmonie1975}. The latter would appear consistent with temperature and strain-rate dependence of the transition to stacking fault shear. Coarsening and dissolution of the $\gamma'$ microstructure at high temperatures (Figure~\ref{fig:Fig14_Breakdown}(d)) may also play a role by promoting dislocation activity in the $\gamma$ channels \cite{Coakley2017, Muller2024}. Nevertheless, since the mobility of the stacking fault configurations is yet to be quantified, it is unclear whether the rate limiting step occurs in the $\gamma$ matrix or the $\gamma'$ precipitates. 

\subsection{Micromechanical yield strength models}

Micromechanical descriptions of the yield strength of the two phase superalloys have been developed based on the assumption of strong and weak dislocation coupling in the $\gamma'$ precipitates \cite{Reppich1982a, Reppich1982b, Kozar2009, GalindoNava2016}. In the weak coupling case, precipitates are assumed to be sufficiently small that the leading dislocation may shear through a row of precipitates independently of the trailing one. In contrast, in the strong coupling case, precipitates are assumed to be large enough that the leading dislocation cannot shear through a precipitate before a trailing one arrives. In the former case the dislocation may bow significantly between the precipitates whereas the latter is approximately straight. 

A unified description of these processes has been developed by Galindo-Nava \textit{et al}. \cite{GalindoNava2016}, based on the seminal work of Friedel \cite{Friedel1964}. They noted that the transition between each regime is defined when half the repelling force of the APB fault, $\gamma_{\text{APB}}^{(111)}r_m$, equals the line tension, $\mu b^2$, where $r_m$ is the precipitate size at the transition. A force balance on the leading dislocation including the force exerted by the applied stress in the precipitate, then gives the critical resolved shear stress for all precipitate sizes ($r$):
\begin{equation}
\label{eq:Galindo_Nava}
\tau_p = \frac{\gamma_\mathrm{APB}\, l_1}{2b\left(\Lambda_1 + 2r\right)}.
\end{equation}
where $l_1$ is the length of the leading dislocation cutting a precipitate of radius $r$, which can be shown to be
\begin{equation}
l_1 =
\begin{cases}
2r & \text{if } r < r_m,\\
2\left(r^2 - (r - r_m)^2\right)^{1/2} & \text{if } r \geq r_m.
\end{cases}
\end{equation}
Here, $r < r_m$ corresponds to weak pair coupling, whereas $r \geq r_m$ corresponds to strong pair coupling.
Furthermore, $\Lambda_1$ is the effective spacing of obstacles sampled by the leading dislocation (Friedel spacing) as it varies continuously from bowed to straight:
\begin{equation}
\Lambda_1 = \max\left( \left( \frac{T}{\gamma_\mathrm{APB}\, r} \right)^{1/2} L,\; L - l_1 \right),
\end{equation}
where $T$ is the dislocation line tension and $L$ is the mean inter-particle spacing. 

Equation~\ref{eq:Galindo_Nava} has recently been extended to model temperature-dependent yield strengths of a Ni-based superalloy by Muller et al \cite{Muller2024}. In their model they include a description of the influence of equilibrium $\gamma'$ dissolution from CALPHAD as well as contributions from Hall-Petch, solid-solution, coherency and Orowan strengthening. Whilst applied to polycrystalline Ni-based superalloys, the model underpredicts the athermal plateau regime, instead predicting a weak negative temperature dependence. One possible explanation is the assumption of a temperature dependent $\gamma_{\text{APB}}^{(111)}$ energy, which arises from the temperature dependent changes in composition in their CALPHAD calculations. The in-situ TEM measurements of Kruml \textit{et al}. \cite{Kruml1997} imply that in stoichiometric Ni$_3$Al over $300-600$K, $\gamma_{\text{APB}}^{(111)}$ decreases by $\sim10\%$, though significant error bars arise due to the associated scatter in the dislocation widths.

Perhaps more concerningly, since Equation~\ref{eq:Galindo_Nava} does not include contributions from Kear--Wilsdorf locking, it provides no account of the anomalous yielding regime at high temperatures. In the case of Muller \textit{et al}. \cite{Muller2024} this contribution was treated phenomenologically as being:
\begin{equation}
    \Delta \sigma_{\text{anom}}=f\sigma_y^{\text{Ni$_3$Al}}(T)
\end{equation}
where $\sigma_y^{\text{Ni$_3$Al}}(T)$ is the experimentally measured temperature-dependent yield strength of pure Ni$_3$Al and $f$ is the $\gamma'$ volume fraction. The influence of Kear--Wilsdorf locking, if it occurs, on the measured temperature dependent yield strengths is yet to be firmly micromechanically quantified. 
\section{Discussion: unanswered questions and suggested future work}

\subsection{Role of Kear--Wilsdorf locking in the high-temperature deformation of Ni-based superalloys}
The origin of the high-temperature yield strengths of the Ni-based superalloys remains unresolved. The anomalous yielding response has long been attributed to Kear--Wilsdorf locking \cite{Copley1967, Shah1984, ScheunemannFrerker1992, WangKoh2023}, as commonly observed in L1$_2$ intermetallics. However, the formation of such locks has yet to be observed on dislocations actively shearing $\gamma'$ precipitates, leaving the origin of the high temperature yield anomaly unresolved. 

A central difficulty is the lack of direct experimental evidence for the operative mechanisms. Dislocation shearing of $\gamma'$ cannot yet be resolved in-situ, leaving interpretations dependent on post mortem observations \cite{FellerKniepmeier1996, Parsa2024, Mann2024}. Kear--Wilsdorf locking is typically inferred from the presence of screw dislocation dipoles dissociated onto the $\{010\}$ cross-slip plane \cite{Sun1988, ScheunemannFrerker1992, WangKoh2023}, however, such configurations appear more consistent with dislocation debris associated with work hardening rather than yield. Resolving such strongly coupled dislocation configurations within precipitates only $\sim100\text{'s nm}$ across remains experimentally challenging. Advances in aberration-corrected STEM may provide a route forward. Recently, Karpstein \textit{et al}. \cite{Karpstein2024} demonstrated that this technique can be applied to unambiguously identify stacking faults in $\gamma'$, suggesting that similar approaches could establish the nature of locked configurations in the two-phase alloys.    

The theoretical understanding of locking is similarly limited. Although single-phase Ni$_3$Al has long served as a model system for $\gamma'$ deformation, the underlying locking mechanism remains uncertain. The PPV model \cite{Paidar1984} provides the most developed description, yet its relies on linear elastic predictions of the core-mediated processes, which is highly unreliable at such length scales. Moreover, the model fails to reproduce the relative strengths of the anomaly observed across L1$_2$ compounds, including Ni$_3$Al, Ni$_3$Ga, Pt$_3$Ti, Ni$_3$Ge and Ni$_3$Si \cite{Zelin2026}. Consequently, the conditions governing the activation of Kear--Wilsdorf locking within $\gamma'$ cannot presently be predicted. Resolving these limitations requires an atomistic description of cross-slip capable of capturing the relevant core transformations and associated energy barriers. Such calculations have traditionally been constrained by the limited transferability of classical EAM potentials, which predict physically unrealistic cross-slip barriers \cite{Parthasarathy1996, Ngan2004}. Recent developments in machine-learning interatomic potentials, demonstrated by Xu \textit{et al}. \cite{Xu2024b}, offer a potential route towards a more reliable description. 

Beyond the uncertainty surrounding locking itself, the transition to stacking fault shear in the two-phase alloys must also be considered. As shown in Fig.~12(b), the anomalous regime contracts with decreasing strain rate in marked contrast to the weak strain-rate sensitivity observed in Ni$_3$Al. This demonstrates that the extent of the anomaly is also limited by the eventual transition to strongly rate sensitive stacking fault mediated shear. The temperature dependence of the yield strength in the two-phase alloys therefore cannot be understood solely in term of Kear--Wilsdorf locking, but must also account for the kinetics of these competing mechanisms. 

\subsection{Towards resolving the origin of the breakdown of the anomalous yielding effect}

The breakdown of the anomalous yielding effect sets an upper limit on the superalloy operating temperatures, yet no predictive model of $T_p$ exists. In the two-phase alloys, breakdown coincides with a transition to stacking-fault mediated shear of $\gamma'$. The rate of this transition may be limited either by nucleation of stacking-faults at the $\gamma/\gamma'$ interface or by their subsequent growth through the precipitates. Existing models treat it almost exclusively as a growth problem \cite{Barba2017, Bezold2024}, in which the diffusion of segregating species to the leading partials controls fault propagation. The nucleation step has received comparatively little attention, as such the rate-limiting step remains uncertain. 

The emphasis on growth reflect the origins of the mechanistic picture in creep studies. The recent model of Bezold \textit{et al}. \cite{Bezold2024}, for instance, takes the density of nucleated configurations as an experimental input and does not address the stress or temperature at which the faults first form. Furthermore, their calculations suggest that under diffusion limited conditions, stacking-fault shear contributes little to the imposed strain at high strain rates. This raises the question of whether propagation is the limiting step under yielding conditions. The post-yield response of the engineering stress-strain curves does not support this picture. As demonstrated in Figure~\ref{fig:Fig11_Two_phase}(a), at elevated temperatures the strong work hardening post yield associated with the anomalous yielding regime, gives way to an upper yield point followed by a plateau. This behaviour is characteristic of a mechanism that is difficult to initiate but easy to sustain.

Where nucleation has been considered, it is generally attributed to the segregation of heavy alloying elements to the leading edge of the initial fault configurations, which lowers their nucleation barrier \cite{Smith2017, Barba2018}. This picture, however, ignores the rise in flow stress in the anomalous yielding regime, which would also contribute to the nucleation of stacking fault configurations. The influence of strain rate on the breakdown regime in Figure~\ref{fig:Fig11_Two_phase}(a) provides strong evidence for this, which demonstrates a simultaneous decrease in the strength of the anomaly and $T_p$ at lower strain rates, where diffusion-assisted events are expected to be more significant. If correct, this hypothesis implies an intrinsic coupling between the strength of the anomaly and its own breakdown. 

Finally, the nucleation of stacking faults also depends on the nature of the dislocation reactions at the $\gamma/\gamma'$ interface. Current models imply that unlike $a/2\langle110\rangle$ matrix dislocations must readily form on adjacent $\{111\}$ planes \cite{Rae2007, Smith2016, Bezold2024}, yet how these configurations arise is uncertain. If formed by cross-slip, entry is primarily stress controlled  \cite{LeonCazares2022}. However, if climb assisted formation is the rate limiting step, nucleation would be expected to be strongly rate-dependent. In both cases, if the formation of such configurations is the rate limiting step, the breakdown would be expected to be promoted by coarsening of the $\gamma'$ microstructure, as demonstrated in Figure~\ref{fig:Fig14_Breakdown}(d) \cite{Muller2024, Coakley2017}. 

\subsection{Disentangling the effects of strain, orientation and loading conditions}

The current mechanistic understanding of yielding in the Ni-based superalloys relies on post-mortem observations, from which the active dislocation processes at yield are inferred. Such an approach leads to a number of systematic limitations as discussed in depth by Veyssiere \cite{Veyssiere1991}. Firstly, post-mortem features may not necessarily reflect processes occurring at yield, as exemplified in the single phase L1$_2$ compounds where considerable emphasis has been placed on the role of interconnecting superkink segments despite their in-situ mobilities remaining unclear. Secondly, the same post-mortem features have also supported a number of mutually inconsistent models of anomalous yielding, highlighting a degree of subjectivity in their interpretation. 

A second difficulty is that the observed microstructure depends strongly on the strain at which it is sampled. This is illustrated most clearly in the work of Wang-Koh \textit{et al}. \cite{WangKoh2023}, where for CMSX-4 deformed at low strain rates at $750^\circ$C, APB shearing is seen to give way to stacking fault shear at high strains. A microstructure sampled at $1\%$ or $10\%$ strain in the same test would therefore suggest entirely different mechanisms, yet deformation microstructure have variously been reported after 0.5-1\% plastic strain \cite{Mansoz2024, Bandorf2026}, after $\sim2$--$5\%$ \cite{Caron2011, Barba2020, Karpstein2024}, and in some cases from specimens taken to rupture \cite{FellerKniepmeier1996, Utada2024}. Furthermore, because deformation is often concentrated in localised bands, the location of where deformation is imaged in the foil may also influence the active dislocation features. 

The interpretation is furthermore complicated by the strong dependence of the active mechanism on the the orientation and sign of the applied load. A demonstrative example of this effect is the formation of microtwins, which are known to be favoured in compression for $[001]$ oriented single crystals and in tension for $[011]$ single crystals \cite{Kakehi1999, Qu2024}. Even small deviations from $[001]$ have been demonstrated to significantly effect yield, changing deformation from homogeneous slip on multiple $\{111\}$ slip systems to localised single slip in the form of narrow bands \cite{Utada2024}, which are linked to the formation of serrated flow \cite{Kubin1995, Segersall2013, Rowlands2023}. 

Further work is needed to address the limitations of the conventional approach to characterising the yield response of superalloys. In-situ techniques such as TEM straining experiments and scanning tunnelling microscopy, applied in the case of Ni$_3$Al, have already proven a powerful approach to understanding the glide of individual dislocations, however, they are yet to be applied to the two-phase alloys. On the macroscopic scale, recent full field digital image correlation (DIC) has recently been applied to quantify in-situ strain localisation \cite{Utada2024} and heterogeneity introduced by misorientations, while in-situ neutron and high energy X-ray diffraction has been used to investigate microstructural evolution in-situ at elevated temperatures \cite{Coakley2017}. Finally, high-throughput mechanical testing and characterisation is needed to systematically map the influence of small misorientations, loading sense and microstructure on the yield response rather than from isolated studies. 

\section{Conclusions}
\label{section8}
The high-temperature strength of the Ni-based superalloys is classically attributed to anomalous yielding of the $\gamma'$ phase, which arises from the thermally activated cross-slip of screw dislocations into Kear--Wilsdorf locks. But this simple picture masks much greater complexity. It remains unresolved how these locks control yielding in both single-phase L1$_2$ compounds and the two-phase Ni-based superalloys. 

Despite decades of study, there is no universally agreed model of anomalous yielding in L1$_2$ compounds. While existing models agree that anomalous yielding arises from the exhaustion of mobile dislocations via Kear--Wilsdorf locking, they disagree on how dislocations are remobilised. The PPV model remains the most complete description of lock formation, yet it treats the intrinsically core-level transformation within the framework of linear elasticity and fails to reproduce anomaly strengths across L1$_2$ compounds. Consequently, neither the magnitude of the anomaly nor the conditions for its activation can yet be predicted from first principles. 

In Ni-based superalloys, the origin of the yield strength anomaly is also yet to be established. The activation of Kear--Wilsdorf locking in $\gamma'$ has been inferred indirectly from the presence of screw dipoles dissociated onto $\{010\}$. However, the Kear--Wilsdorf locks observed in the bulk L1$_2$ compounds are typically longer than the $\gamma'$ precipitates themselves. The formation of screw dipoles may therefore be reasonably associated with a dislocation debris. Until locking is observed on dislocations actively shearing $\gamma'$, it cannot be assumed that the single-phase Ni$_3$Al picture is transferable to the two phase alloys. 

The breakdown of the anomaly in the superalloys has been linked to the formation of stacking faults in $\gamma'$, rather than the cube glide seen in bulk L1$_2$ intermetallics. No predictive model of the breakdown temperature, $T{\mathrm{_p}}$ exists, and it is unknown whether fault nucleation or growth is rate-limiting. The strain-rate dependence of the breakdown suggests that the anomaly may promote its own breakdown,  by raising the stresses available to nucleate such fault. Because this breakdown sets the upper service temperature of these alloys, identifying its rate-limiting step is of direct technological importance. 

Much of this uncertainty stems from a reliance on post-mortem observations. The same deformation microstructures have supported mutually inconsistent models, for instance in L1$_2$ intermetallics. In superalloys, the observed mechanisms also depend strongly on the strain at which they are sampled, strain-rate, crystallographic orientation and loading sense. Mechanisms inferred from isolated post-mortem studies should therefore be treated with caution. 

These questions are, however, now becoming tractable.
Aberration-corrected STEM has been used to resolve dislocation cores and planar faults in $\gamma'$, while  in-situ high-resolution slip trace analysis and TEM straining have been demonstrated in Ni$_3$Al. In-situ diffraction can further track load partitioning and microstructural evolution during deformation at temperature. At the macroscopic scale, DIC strain mapping and high-throughput testing can systematically map how strain, orientation and loading sense influence yield. Machine-learning interatomic potentials coupled with mesoscale dislocation dynamics models also offer a route to physically based simulations of precipitate shearing and cross-slip. Together, these developments offer a realistic opportunity to resolve this longstanding metallurgical problem. 

\section*{Acknowledgements}
The authors would like to thank Melvin Z. Miquel for providing the data used in Figure~\ref{fig:Fig11_Two_phase} and Tresa M. Pollock for valuable discussions during the preparation of this review. 

\section*{Statements and Declarations}

\subsection*{Ethical considerations}
Not applicable.

\subsection*{Consent to participate}
Not applicable.

\subsection*{Consent for publication}
Not applicable.

\subsection*{Declaration of conflicting interests}
The authors declared no potential conflicts of interest with respect to the research, authorship, and/or publication of this article.

\subsection*{Funding}
Benjamin Zelin acknowledges financial support from the University of Oxford through the Clarendon Fund. Roger Reed acknowledges the Royal Academy of Engineering for funding and support as Research Chair, as well as the CNRS of La R\'epublique de France for a Fellow Ambassador position. Yilun Gong acknowledges funding from the European Innovation Council (EIC) through the Horizon Europe project PREDICT (Grant No. 101219185).

\subsection*{Data availability}

No new experimental or simulation data were generated in this review. Data reproduced, adapted, or re-plotted in the figures are available from the cited sources, subject to the original publishers' permissions. Data provided by Melvin Z. Miquel for Figure~\ref{fig:Fig11_Two_phase} may be available from the corresponding author upon reasonable request and subject to permission from the original data provider.

\subsection*{Declaration of generative AI and AI-assisted technologies}

During preparation of this manuscript, the authors used ChatGPT-5 to assist with language editing, proofreading, and streamlining of wording. The authors reviewed and edited all AI-assisted output and take full responsibility for the content of the article. No AI tool was used to generate research data, figures, numerical analyses, or scientific conclusions.

\printacronyms[display=all,name=Abbreviations]
\acresetall

\bibliographystyle{unsrt}   
\bibliography{references}

\end{document}